\documentclass[twocolumn]{aastex631}

\usepackage{amsmath}

\newcommand{\tess}{\textit{TESS}}
\newcommand{\rearth}{\ensuremath{R_\oplus}}
\newcommand{\rsun}{\ensuremath{R_\odot}}
\newcommand{\msun}{\ensuremath{M_\odot}}
\newcommand{\searth}{\ensuremath{S_\oplus}}
\newcommand{\tic}[1]{TIC~#1}

\shorttitle{30 TESS planet candidates around K and M dwarfs}
\shortauthors{Faschian}

\begin{document}

\title{Thirty Planet Candidates around K and M Dwarfs from an Independent Search of TESS Light Curves}

\author{Marc Faschian}
\affiliation{Tannenbaum Media (independent research), Germany}
\email{marc@tannenbaum-media.de}

\begin{abstract}
We present a catalog of 30 transiting-planet candidates around K and M dwarfs identified in an independent search of public light curves from the Transiting Exoplanet Survey Satellite (\tess). The search covered 10,334 stars with two-minute-cadence SPOC light curves and 55,080 stars with at least five sectors of TESS-SPOC full-frame-image light curves, using a box-least-squares period search, an automated light-curve and pixel-level triage, and an automated second-stage vetting with transit fits and statistical false-positive estimates. Every signal reported here was then vetted individually with light-curve tests across sectors, years and independent pipelines, difference-image analyses that test all resolved Gaia DR3 neighbors, archival imaging and spectroscopy, and the statistical-validation tool TRICERATOPS. None of the 30 signals is a TESS Object of Interest (TOI) or a community TOI. However, at least 28 of them had been reported before (two in refereed catalogs, four as SPOC threshold-crossing events, the others in online catalog tables and public data repositories); we list these reports; for these signals our work is an independent detection and vetting, not a discovery. For the other two we found no prior report in the sources we searched. The candidates have orbital periods of 0.34--18.7\,d and radii of 0.98--3.38\,\rearth; five have periods shorter than one day, three receive less than 3.1 times the Earth's insolation, and 12 orbit M dwarfs. False-positive probabilities range from 0.0008 to 0.25; three candidates reach FPP\,$<0.015$ only when archival adaptive-optics contrast curves are included, and we do not claim statistical validation for any of them, because unresolved bound companions cannot be excluded without new high-resolution imaging. We describe the pipeline, its recovery of known planets and injected signals, and observing opportunities for ground-based follow-up.
\end{abstract}


\section{Introduction} \label{sec:intro}

The Transiting Exoplanet Survey Satellite \citep[\tess;][]{Ricker2015} has observed most of the sky repeatedly since 2018. Its two-minute target-pixel data and full-frame images (FFIs) are processed into public light curves by the Science Processing Operations Center \citep[SPOC;][]{Jenkins2016}, by the TESS-SPOC FFI pipeline \citep{Caldwell2020} and by the Quick-Look Pipeline \citep[QLP;][]{Huang2020a,Huang2020b,Kunimoto2021,Kunimoto2022}. Transit-like signals that pass the mission vetting are released as TESS Objects of Interest \citep[TOIs;][]{Guerrero2021}. Signals with low signal-to-noise ratio (SNR), signals whose transits fall mostly in FFI data, and periods below the half-day lower limit of the SPOC transit search can fall below these thresholds. Independent searches of the public data therefore continue to add candidates, from citizen-science projects such as Planet Hunters TESS \citep{Eisner2021} to machine-learning and uniformly vetted searches such as Nigraha \citep{Rao2021}, COUNTESS \citep{Hotnisky2026}, RAVEN \citep{Lafarga2026} and the ULTRASAT-field search of \citet{Lastovka2026}, and to a growing number of individual searches whose results are deposited in public data repositories or posted as preprints \citep[e.g.,][]{Eumemic2026,Vora2026,Claybrook2026,Goyal2026}.

Small planets around nearby K and M dwarfs are particularly valuable: their transits are relatively deep, and many of the hosts are bright enough in the near infrared for mass measurements and atmospheric studies. In this paper we describe an independent search of public \tess\ light curves of K and M dwarfs and present the 30 planet candidates that survived a two-stage automated triage and a subsequent individual vetting of each signal. None of the 30 signals is listed as a TOI or a community TOI (CTOI) on the ExoFOP-TESS website as of 2026 December 12. They are, however, not new discoveries in general: a search of the literature, of the online tables of catalog papers, of public data repositories (Zenodo, GitHub) and of the threshold-crossing-event (TCE) lists of the SPOC two-minute and TESS-SPOC FFI searches showed that at least 28 of the 30 signals had been reported before this work, two of them in refereed catalogs \citep{Rao2021,Lastovka2026}; for the other two we found no prior report in the sources we searched (Section~\ref{sec:prior}). These prior reports are listed in Table~\ref{tab:prior} (Section~\ref{sec:prior}); for these signals our contribution is an independent detection and vetting. A further candidate found by the same search, \tic{9066956}, was removed from the list because it had been reported in public data repositories \citep{Edwards2026b,Benoit2026b,Barve2026b} and independently detected and statistically validated by \citet{Velardo2026}; our independent vetting of that signal agrees with their result.

Section~\ref{sec:data} describes the data, Section~\ref{sec:search} the search and the automated triage, and Section~\ref{sec:vetting} the individual vetting. Section~\ref{sec:validation} summarizes tests of the pipeline on known planets and injected signals. The candidates are presented in Section~\ref{sec:results} and discussed in Section~\ref{sec:discussion}; Section~\ref{sec:summary} gives a summary.

\section{Data} \label{sec:data}

\subsection{TESS light curves} \label{sec:lc}

The search used three groups of targets (Table~\ref{tab:scope}).

\textit{Two-minute targets.} The first group consisted of stars with SPOC two-minute PDCSAP light curves \citep{Jenkins2016} from sectors 1--109. Targets were selected from the TESS Input Catalog \citep[TIC;][]{Stassun2019,Paegert2021} with $9 \le T \le 13$, $0.2 < R_\star < 1.5\,\rsun$, $3000 < T_{\rm eff} < 6500$\,K, $\log g > 4.0$ and a contamination ratio below 0.3. Of the 5,320 stars that met these criteria, the 1,614 stars with the longest coverage (26--45 sectors, mostly in the continuous viewing zones) were searched first. The sample was later extended by 3,706 further stars from this pool, by 907 stars with relaxed limits ($T \le 14$, contamination $\le 0.5$) and by 4,107 stars with at least ten sectors, for a total of 10,334 stars.

\textit{FFI targets.} The second group started with 1,499 faint M dwarfs ($13\le T\le15.5$, $2800<T_{\rm eff}<5200$\,K, within 10\arcdeg\ of the ecliptic poles, at least 15 FFI sectors and no two-minute data) and was then extended to K and M dwarfs within 200\,pc according to the TIC (two distance bins, 0--100 and 100--200\,pc) with $2600 < T_{\rm eff} < 5300$\,K, $0.08 < R_\star < 0.9\,\rsun$ and at least three sectors of TESS-SPOC FFI light curves \citep{Caldwell2020}. For each of the 141,984 FFI targets processed, all available TESS-SPOC PDCSAP light curves were downloaded; the 55,080 stars with at least five usable sectors were searched.

\textit{Known-planet hosts.} The third group comprised 9,351 stars that host a TOI not classified as a false positive or a confirmed planet. In these light curves all known transits were masked before the search for additional signals (Section~\ref{sec:multi}).

Known TOIs, CTOIs, confirmed planets from the NASA Exoplanet Archive, and eclipsing binaries from the TESS EB catalog \citep{Prsa2022} were excluded from the first two groups before the search; all detections were additionally cross-matched by position (4\arcsec) with these lists and with Kepler and K2 objects of interest. Only cadences with quality flag zero were used. Light curves were retrieved from the Mikulski Archive for Space Telescopes (MAST), in part with lightkurve \citep{Lightkurve2018}. In the second stage (Section~\ref{sec:stage2}) and in the individual vetting, light curves from QLP \citep{Huang2020a,Kunimoto2021}, light curves of the TESS All-Sky Rotation Survey \citep[TARS;][]{TARSdata,Boyle2026} and, for some targets, TGLC \citep{Han2023} and TASOC \citep{Handberg2021} light curves were used as independent cross-checks, together with our own photometry on TESScut cut-outs \citep{Brasseur2019}. The same machinery was also applied to Kepler long-cadence light curves; that search is not complete and is not part of this paper.

\begin{deluxetable}{lrr}
\tablecaption{Scope of the search (status 2026 December 11) \label{tab:scope}}
\tablehead{\colhead{Group} & \colhead{Stars} & \colhead{Main product}}
\startdata
2-min targets, round 1 & 1,614 & SPOC PDCSAP \\
2-min targets, extensions & 8,720 & SPOC PDCSAP \\
FFI K/M dwarfs ($\ge5$ sectors) & 55,080 & TESS-SPOC PDCSAP \\
Known-planet hosts (masked) & 9,351 & SPOC/TESS-SPOC, QLP \\
\enddata
\tablecomments{The 8,720 stars of the 2-min extensions are 3,706 + 907 + 4,107 stars from three successive target lists (Section~\ref{sec:lc}). 86,904 further FFI targets had fewer than five usable sectors and were not searched.}
\end{deluxetable}

\subsection{Stellar parameters} \label{sec:stars}

Stellar parameters were taken from TIC~8.2 \citep{Stassun2019,Paegert2021} and Gaia DR3 \citep{Gaia2016,GaiaDR3}. For M and late-K dwarfs the radius and mass were recomputed from the absolute $K_s$ magnitude with the empirical relations of \citet{Mann2015} and \citet{Mann2019}, using the Gaia DR3 parallax; effective temperatures were checked against the color relations of \citet{Mann2015}. For earlier K dwarfs the TIC values were compared with Gaia DR3 FLAME and GSP-Phot/GSP-Spec parameters and with a Stefan--Boltzmann radius from the bolometric flux. For every host the Gaia DR3 renormalised unit weight error (RUWE), the astrometric excess noise, the non-single-star tables and the variability tables were inspected, and the position of the star in the color--magnitude diagram was compared with the main sequence to detect over-luminous (possibly binary) hosts. Archival spectroscopy from APOGEE DR17 \citep{Abdurrouf2022}, GALAH \citep{Buder2021}, LAMOST, RAVE and the Gaia DR3 radial-velocity catalog was used where available to test for velocity variations and double-lined spectra.

\section{Search pipeline} \label{sec:search}

\subsection{Detrending and period search} \label{sec:bls}

Each sector was normalized by its median and detrended with a robust biweight filter of 1.0\,d window \citep[wotan;][]{Hippke2019}. Upward outliers above five times the median absolute deviation were removed, and 0.3\,d of data were discarded at each edge of gaps longer than 0.5\,d, because a first run without this edge cut produced mostly ramp artifacts at the start of TESS orbits. A test with 288 injected transits into 48 stars gave the same recovery for biweight windows of 1.0 and 0.5\,d and for an adaptive window (Section~\ref{sec:inj}).

Periodic signals were searched with the box-least-squares algorithm \citep[BLS;][]{Kovacs2002} as implemented in astropy \citep{Astropy2013,Astropy2018,Astropy2022}, on light curves binned to 40\,min (two-minute targets, main search) or 30\,min (FFI targets and the short-period searches). The main search of two-minute targets covered periods of 1--120\,d (at most one third of the time span) with trial durations from 1.5 to 13\,h, staggered with period; a search for ultra-short periods (USP) covered 0.2--1.0\,d with durations of 0.75--2\,h; and a short-transit search covered 0.25--10\,d with durations of 0.5--1.25\,h, adding the BLS spectra of observing blocks separated by more than 30\,d incoherently before a coherent refinement. The FFI search covered 0.25--5\,d (durations 0.5--2\,h) and 5--40\,d (1--4\,h). The period grid was uniform in logarithmic frequency, with a step chosen such that the phase drifts by at most 1/1.5 of the shortest trial duration over the full time span. Transit least squares was not used. The signal detection efficiency (SDE) was computed as the BLS power minus a running median, divided by a robust scatter. In addition, a red-noise SNR was computed as the box depth divided by $\sigma_{\rm box}/\sqrt{N_{\rm tr}}$, where $\sigma_{\rm box}$ is the robust scatter of out-of-transit box means of the same duration and $N_{\rm tr}$ the number of transits with data. A signal was retained if SDE\,$\ge10$, red-noise SNR\,$\ge8$, at least three transits were covered and no single transit carried more than half of the signal (SDE\,$\ge12$ and SNR\,$\ge9$ for two-minute stars with fewer than 15 sectors).

The BLS computation was also run on a graphics processor through a custom kernel that reproduces the astropy implementation step by step in double precision; in 194 comparisons (150 searches of 50 random stars, eight TOIs and 36 injections) the GPU and CPU results were bitwise identical.

\subsection{Stage 1: automated triage} \label{sec:stage1}

Every signal above threshold was first tested with simple diagnostics on the folded light curve, and flagged if (1) the best duration hit the upper end of the grid (a common signature of stellar variability), (2) the flux at phase 0.5 deviated by $\ge4\sigma$ (secondary eclipse or sinusoidal variability), (3) the out-of-transit $\chi^2$ per degree of freedom was $\ge8$, (4) odd and even transit depths differed by $\ge3\sigma$, (5) the period was close to the 13.7\,d TESS orbit, (6) for $\le12$ transits, the strongest noise dips of the same light curve reached $\ge60\%$ of the transit signal, or (7) the individual transit depths were inconsistent.

The depth-consistency rule (7) was revised during the search, after tests showed that it rejected genuine planets in multi-planet systems (e.g., TOI-270\,c, L\,98-59\,b and c, TOI-700\,c). In the revised rule, depth uncertainties of individual events combine the per-sector box noise with a 15\% systematic floor. A signal is flagged if (a) the $\chi^2$ of the event depths has $p<10^{-3}$ and $\chi^2/{\rm dof}>2.5$ (each event's contribution clipped at 16), (b) the depth of a group of events (per sector or per half of the data, groups with expected SNR\,$\ge4$ only) lies more than $4\sigma$ outside a tolerance band of a factor 1.5 and differs by more than a factor of two, or (c) a single event carries more than 60\% of the total SNR$^2$. The calibration of this rule is described in Section~\ref{sec:eich}.

Unflagged signals were ranked with a transparent heuristic score of 0--100 that combines the red-noise SNR, the ratio of the observed duration to the duration expected from the TIC stellar density, the odd/even, secondary-eclipse, out-of-transit and depth-consistency statistics, the fraction of individual transits with positive depth, the noise-dip ratio, the implied radius and the contamination ratio. A trapezoid fit then rejected signals with a duration more than 1.6 times the expected central-transit duration, with odd/even differences $\ge3\sigma$, secondary eclipses $\ge5\sigma$, or different depths in the two halves of the data. A quick pixel-level test followed: for two-minute targets, difference images and a Gaussian point-response-function (PRF) fit over up to 12 sectors; for FFI targets, the same on TESScut cut-outs of up to eight sectors with all Gaia DR3 neighbors propagated to the observing epoch. Signals attributed to a neighbor were cross-matched with variable-star catalogs and recorded as background eclipsing binaries. Surviving signals were passed to TRICERATOPS \citep{Giacalone2020,Giacalone2021} and to stage 2.

\subsection{Stage 2: automated deep vetting} \label{sec:stage2}

The second stage repeats the analysis of each signal with all available light-curve products. For each sector one product is selected in the order SPOC 2-min, SPOC 20-s (binned to 2\,min), TESS-SPOC, QLP and TARS, with QLP also used as an independent cross-check. The light curves are detrended again with the transits masked (biweight window $\max(0.5\,{\rm d}, 3\,T_{14})$), and the following quantities are computed: odd/even depths, a phase scan for secondary and eccentric eclipses, depths at phases 1/3 and 2/3, depth per sector, per data block and per pipeline (with $\chi^2$ tests after scaling all uncertainties with a red-noise factor $\beta$ derived from the scatter of box depths at random phases), and the depth in SAP versus PDCSAP flux after correction for dilution.

The transit is fitted with batman \citep{Kreidberg2015} and emcee \citep{ForemanMackey2013} (40 walkers, 3,500 steps, circular orbit) with free mid-transit time $T_0$, period $P$, radius ratio $k=R_p/R_\star$, impact parameter $b$ and $\log\rho_\star$, quadratic limb darkening fixed to approximate TESS-band values interpolated in $T_{\rm eff}$ from a coarse table based on \citet{Claret2017}, and supersampling matched to each cadence. The transit-derived stellar density is compared with the catalog density.

The pixel test of stage 2 builds a difference image (in-transit minus local out-of-transit flux) for each sector block from SPOC or TESS-SPOC target pixel files or from $15\times15$-pixel TESScut cut-outs, with pixel uncertainties estimated from 30--300 mock transits at random phases. A Gaussian PRF model with up to 25 Gaia DR3 sources (proper motions propagated to the epoch) is fitted to the out-of-transit image and then to the difference image under the hypothesis that the target or each neighbor is the source. A neighbor is excluded if $\Delta\chi^2\ge25$ against the target, if $\Delta\chi^2\ge9$ together with a centroid $\Delta\chi^2\ge25$, or if it would require an intrinsic eclipse depth above 100\%. The free position of the difference-image source, the in-/out-of-transit centroid shift and the depth as a function of aperture radius are also recorded. TRICERATOPS is run twice (all neighbors, and neighbors excluded by the pixel test set to zero depth). Finally, catalogs (TOI, CTOI, NASA Exoplanet Archive, TESS and Kepler EB catalogs, Gaia DR3 variability and non-single-star tables, SIMBAD, VSX) are queried and ephemerides are propagated. A rule-based score (vetoes for off-target sources, aperture blends, odd/even $\ge4\sigma$, secondary eclipses $\ge5\sigma$ or $R_p>25\,\rearth$; otherwise points starting at 40 and capped at 70, or 80 for FPP\,$<0.015$ and SNR\,$\ge15$) sorts the signals into candidates ($\ge50$), uncertain cases (20--49) and rejections ($<20$). At the time of writing, 360 signals had passed through stage 2.

\subsection{Search for additional planets in known systems} \label{sec:multi}

For the 9,351 known-planet hosts, all known transits were cut out (half-width $\max(T_{14}, T_{14}/2+1\,{\rm h})$ plus three times the propagated ephemeris uncertainty) before detrending, and up to three BLS iterations plus the short-transit search were run. Each detection was compared with the known periods at ratios $n/m$ with $n,m\le4$ and checked for residuals at the mask edges.

\section{Vetting of individual candidates} \label{sec:vetting}

Signals that stage 2 classified as candidates or uncertain were reviewed individually, and the 30 signals presented here were vetted with the following procedure; the full analysis of each signal is documented in a vetting summary (see Data Availability).

\textit{Light-curve tests.} All available products (SPOC 2-min, TESS-SPOC, QLP, TARS and, where available, TGLC or TASOC) were loaded and the transit depth was measured with a fixed transit shape per sector, per year and per pipeline, with empirical uncertainties from several hundred mock transits per sector. We tested odd/even depths, secondary eclipses (phase 0.5 and a full phase scan), the depths at $P/2$, $2P$, $P/3$ and $3P$, ellipsoidal or reflection modulation, the consistency of the transit shape (U versus V) and of the transit-derived stellar density with the host, and transit-timing variations. For ultra-short periods, specific tests excluded an eclipsing binary at twice the period and, for periods close to one day, systematics related to the time of day, momentum dumps or the TESS orbit (Section~\ref{sec:usp}). For most candidates the significance of the signal was also checked with bootstrap and null tests (inverted light curves and cyclically shifted transit times).

\textit{Transit fits.} The final parameters come from batman+emcee fits with a prior on the stellar density from Section~\ref{sec:stars} (``reference fit''), with additional fits without the density prior and joint fits including QLP data. Per-sector uncertainties were scaled by the red-noise factor $\beta$. Limb darkening was fixed to approximate quadratic TESS-band coefficients for the host's $T_{\rm eff}$ based on the tabulations of \citet{Claret2017}.

\textit{Pixel-level tests.} Difference images of all available sectors were fitted with the Gaussian PRF model of stage 2 and, where needed, with an empirical PRF derived from the out-of-transit image. For every Gaia DR3 neighbor that could produce the observed depth we report $\Delta\chi^2$ against the target and the intrinsic eclipse depth it would require. Where the free source position or the centroid showed a residual offset, its significance was calibrated by injecting synthetic transits on the target into the same pixel data and comparing the resulting offsets; neighbors close to the target were additionally tested with the light curves of individual pixels, half-apertures and, in some cases, Zwicky Transient Facility (ZTF) photometry of the neighbor.

\textit{Archival images.} For hosts with significant proper motion, photographic plates of the Digitized Sky Survey (POSS-I, POSS-II, SERC) were inspected for background stars at the star's present position. Seeing-limited 5$\sigma$ contrast curves were derived from Pan-STARRS1 images \citep{Chambers2016} and, in the south, SkyMapper or DECam data. Archival adaptive-optics (AO) contrast curves from ExoFOP-TESS were used for three hosts (Section~\ref{sec:special}; a fourth host, \tic{199608547}, has an unpublished AO image that we did not use).

\textit{Catalogs.} Each host was checked against the TOI and CTOI lists, the NASA Exoplanet Archive, the TESS EB catalog \citep{Prsa2022}, Gaia DR3 variability and non-single-star tables, SIMBAD (including its bibliography), VSX and arXiv, and for most candidates also against the SPOC threshold-crossing-event (TCE) lists. This catalog search did not include public data repositories, the online tables of catalog papers or the full text of the literature, and it missed the prior reports listed in Table~\ref{tab:prior}; the more complete search of prior reports is described in Section~\ref{sec:prior}. All hosts were also cross-matched with Gaia DR4 (Section~\ref{sec:dr4}).

\textit{Statistical validation.} False-positive probabilities (FPP) and nearby-false-positive probabilities (NFPP) were computed with TRICERATOPS \citep{Giacalone2021} using $N=10^6$ draws and typically three or four independent runs, of which we report the mean. Neighbors excluded by the pixel analysis were assigned zero depth. Unless noted otherwise, no contrast curve was used, so the FPPs are conservative with respect to unresolved companions. We adopt the validation thresholds FPP\,$<0.015$ and NFPP\,$<0.001$ of \citet{Giacalone2021}.

\textit{Assessment.} Finally, each signal was assigned a subjective probability that it is a planet transiting the target, as part of the individual vetting, which was carried out by AI-based software agents (Table~\ref{tab:cand}; see Section~\ref{sec:ai}). This is not a statistical quantity; it summarizes residual concerns that are not captured by TRICERATOPS (e.g., modest SNR, residual pixel offsets, depth differences between years). It was capped at 70\% for candidates without independent follow-up observations; one candidate (\tic{161046279}) exceeds the cap because of archival AO imaging and radial velocities.

\section{Validation of the pipeline} \label{sec:validation}

\subsection{Recovery of known planets} \label{sec:recovery}

In the first round, eight TOIs observed at two-minute cadence were searched blindly. TOI-4561.01, 1269.02, 2291.01, 2101.01 and 2252.01 were recovered at their catalog periods (identically on CPU and GPU). TOI-724.01 was missed because its 0.6\,h duration lies below the minimum trial duration of the main search; it was recovered by the short-transit search introduced in the second round. TOI-789.01 appeared only as the second-highest peak, and TOI-700.04 was not recovered.

The multi-planet search (Section~\ref{sec:multi}) was tested by leave-one-out runs on ten known multi-planet systems: in each run one planet was left unmasked. Of 27 unmasked planets, 23 were recovered, 20 at the true period and three at an alias (TOI-256.01 and TOI-1266.01 at half, TOI-561.01 at one third of the period). AU~Mic\,b and c, TOI-561.03 and TOI-561\,e were missed. In ten control runs with all planets masked, no spurious signal passed the thresholds.

Stage 2 was also run on known objects. LHS\,3844\,b (TOI-136.01) was classified as a candidate (score 76\%) with the pixel test on the target, KOI-752.01 (Kepler-227\,b) as a candidate (70\%), and the TFOP false positive TOI-274.01 was rejected because the pixel test placed the source on a neighbor. The automated pixel test assigned Kepler-227\,b to the target and KOI-1075.01 to a neighbor, both correctly, but classified the known centroid false positive KOI-667.01 as on target, showing that offsets below about one Kepler pixel are not detected. In the FFI search, the pipeline independently recovered KOI-531.01 (\tic{158561812}), with the pixel test on target.

\subsection{Calibration of the consistency rule} \label{sec:eich}

The revised depth-consistency rule (Section~\ref{sec:stage1}) was calibrated on three samples. (1) Among 65 stars with confirmed TOIs (3--44 sectors), the old rule flagged 15 (23\%) as inconsistent and the revised rule one (1.5\%). (2) In 109 signals from multi-planet systems, of which 32 are the targeted known planets, the old rule flagged eight of the targets and the revised rule one (L\,98-59\,d, for which fewer than three events are covered and the old rule is used as fallback); no non-target signal passed under either rule. (3) In injections of 80 signals per cell at SNR 12, 25 and 50, the revised rule flagged 1 of 240 consistent signals with 10\% dilution (0.4\%) and 2 of 240 signals whose depth varies by a factor 1.6, while it flagged 20/64/79 (of 80 each) of signals present in only half of the sectors, 0/16/53 of signals with a depth change by a factor 2.5, and 7/26/59 of signals present in only one sector. The calibration does not include a sample of known eclipsing binaries.

\subsection{Injection--recovery tests} \label{sec:inj}

In the first round, 36 box-shaped transits with $P=3$--60\,d were injected into two-minute light curves. BLS recovered 12/12 signals of 1000\,ppm, 9/12 of 600\,ppm and 4/12 of 300\,ppm; 11, 8 and 2 of these also passed all triage filters. In the detrending test (288 injections into 48 stars), 34 of 48 signals of 600\,ppm and 25--27 of 48 signals of 300\,ppm passed all filters, independently of the filter window. These numbers imply that signals deeper than $\sim$600--1000\,ppm (about 2.5--3.5\,\rearth\ for the first-round stars) are recovered with high probability, whereas the sensitivity to signals below $\sim$300\,ppm is low. A systematic injection--recovery campaign for the FFI search has not been carried out, so the completeness of the catalog is not quantified (Section~\ref{sec:limits}).

\section{Results} \label{sec:results}

\subsection{The candidate catalog}

At the time of writing, 502 signals had entered the automated vetting; 373 had been rejected, 65 were still under review and 62 had been classified as candidates by stage 1 or stage 2; the remaining two were an eclipsing binary and the known Kepler candidate KOI-531.01 (Section~\ref{sec:recovery}). After individual vetting, 30 signals are presented here as planet candidates; vetting of the remaining signals continues. Among the rejected signals are numerous background eclipsing binaries identified by the pixel test; they are not discussed here.

\begin{figure*}
\centering
\includegraphics[width=\textwidth,height=0.78\textheight,keepaspectratio]{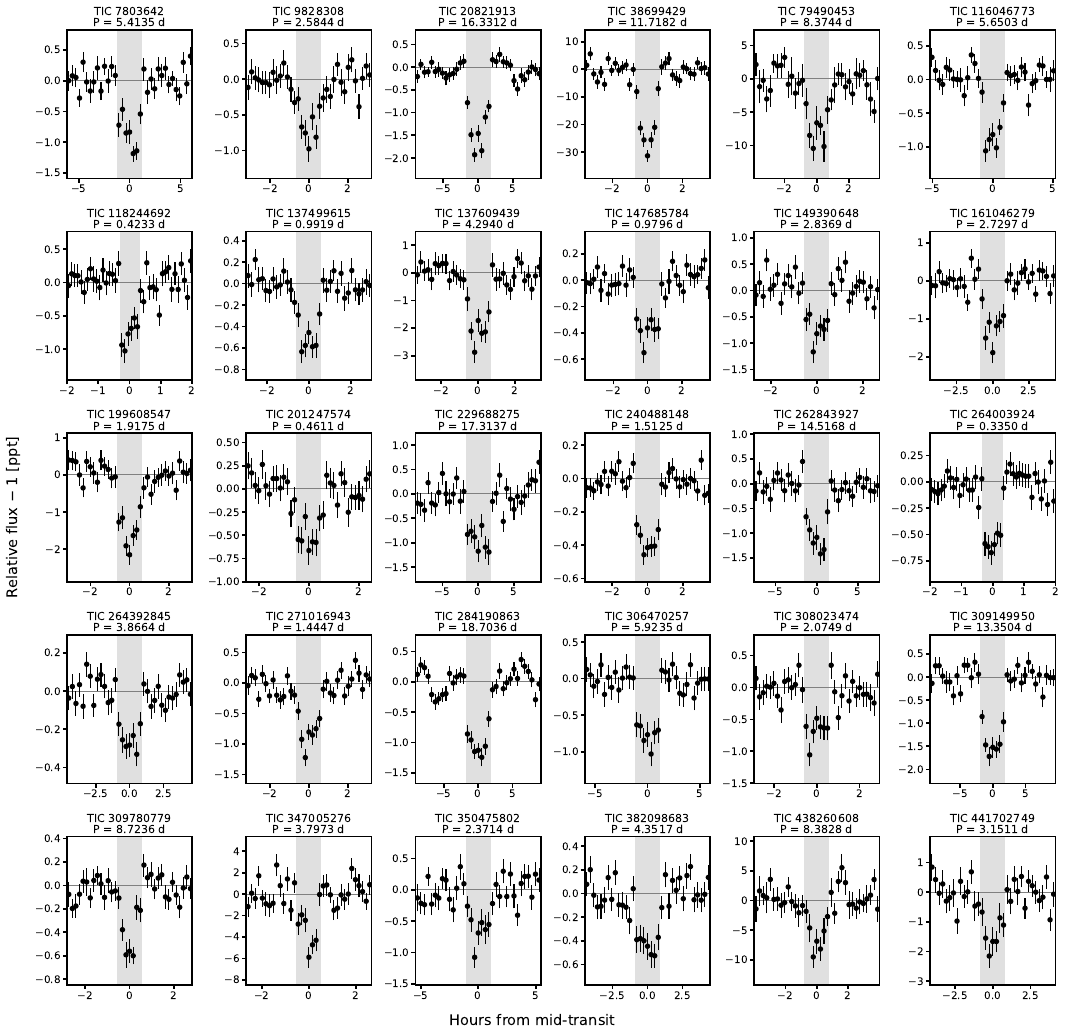}
\caption{Phase-folded light curves of the 30 candidates, binned to about one seventh of the transit duration (black points with standard errors). The shaded band marks the fitted transit duration $T_{14}$. Data: SPOC two-minute PDCSAP flux where available, otherwise TESS-SPOC FFI PDCSAP flux (for \tic{306470257} SPOC two-minute and QLP data), folded on the ephemeris of the reference fit of each candidate. The light curves are those used in the vetting; no model is shown. \label{fig:fold}}
\end{figure*}

\begin{figure}
\centering
\includegraphics[width=\columnwidth]{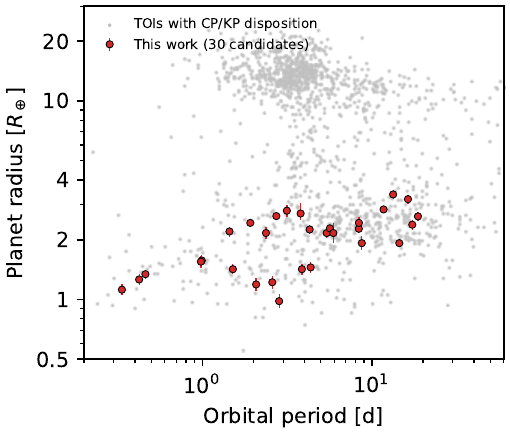}
\caption{Planet radius versus orbital period for the 30 candidates (red) and for TOIs with a TFOPWG disposition of confirmed (CP) or known planet (KP) (gray; TOI catalog of 2026 December 9). \label{fig:rp}}
\end{figure}

\begin{figure}
\centering
\includegraphics[width=\columnwidth]{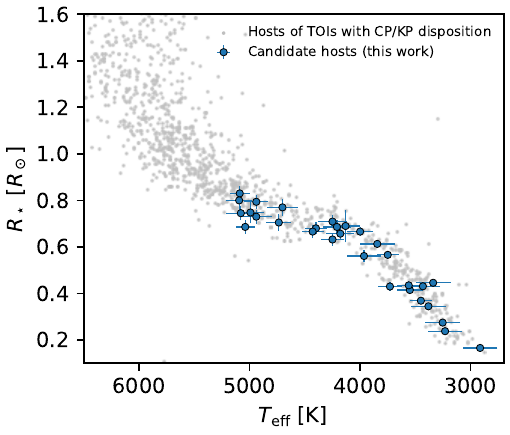}
\caption{Effective temperature and radius of the candidate hosts (blue), compared with the hosts of TOIs with a CP or KP disposition (gray). \label{fig:hrd}}
\end{figure}

Table~\ref{tab:cand} lists positions, magnitudes, transit and planet parameters of the 30 candidates, and Table~\ref{tab:stars} the stellar parameters ($T_{\rm eff}$, $R_\star$, $M_\star$) and further quantities. A machine-readable version is provided with this paper. Figure~\ref{fig:fold} shows the phase-folded light curves, and Figures~\ref{fig:rp} and \ref{fig:hrd} place the candidates in the period--radius plane and the $T_{\rm eff}$--$R_\star$ plane, together with confirmed and known planets from the TOI catalog.

The candidates have periods of 0.34--18.7\,d and radii of 0.98--3.38\,\rearth; 11 are smaller than 1.6\,\rearth. Twelve hosts are M dwarfs ($T_{\rm eff}<3900$\,K) and 18 are K dwarfs, at distances of 36--197\,pc and with $10.0 \le T \le 15.3$. Five candidates have periods below one day. Three receive less than 3.1 times the Earth's insolation: \tic{38699429} ($S\approx0.66\,\searth$), \tic{79490453} ($2.4\,\searth$) and \tic{438260608} ($3.0\,\searth$). The TRICERATOPS FPPs range from 0.0008 to 0.25 and all NFPPs are $\le0.001$. Four candidates have FPP\,$<0.015$ (\tic{308023474}, \tic{9828308}, \tic{161046279} and \tic{309149950}); the first three reach this value only with archival AO contrast curves, and the NFPP of \tic{309149950} (0.001) is at the threshold. Except for \tic{309780779}, the residual FPP is dominated by scenarios with an unresolved companion to the target (planet around a bound or background companion), and eclipsing-binary scenarios are small; for \tic{309780779} (FPP 0.25), eclipsing-binary scenarios on the target or an unresolved companion contribute a substantial part.

\begin{figure*}
\centering
\includegraphics[width=\textwidth]{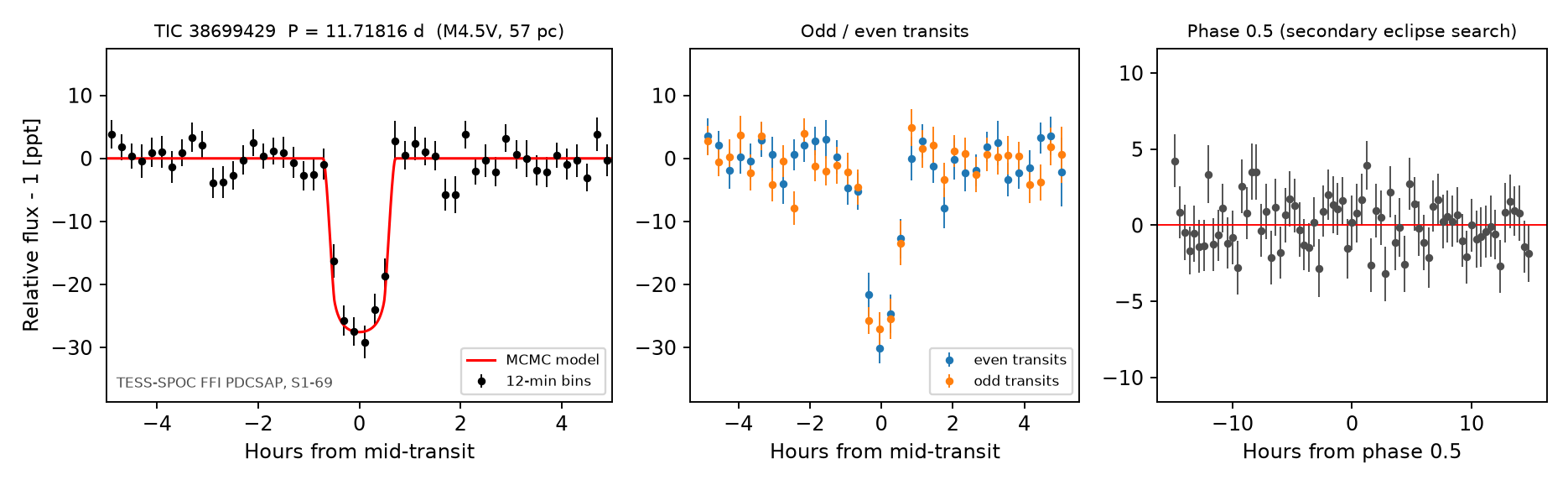}
\includegraphics[width=\textwidth]{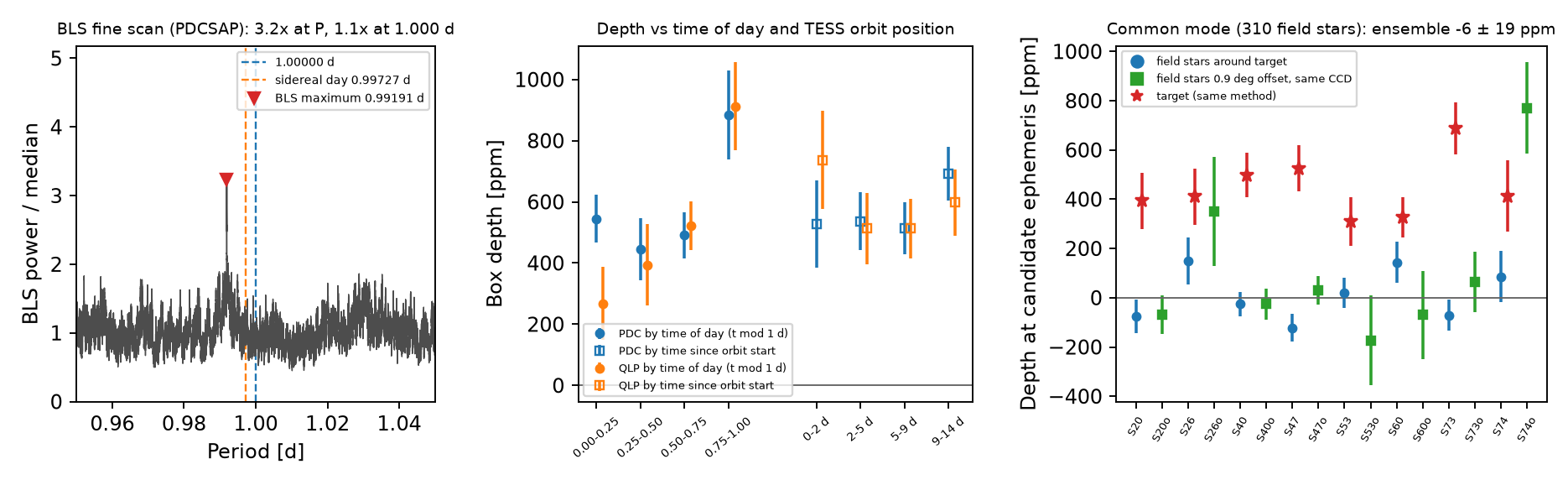}
\caption{Examples of light-curve vetting. Top: \tic{38699429} (TESS-SPOC FFI PDCSAP, sectors 1--69): folded transit with the MCMC model (left), odd and even transits (middle) and the light curve around phase 0.5 (right). Bottom: test of the USP candidate \tic{137499615} ($P=0.99192$\,d) for one-day systematics: BLS fine scan around 1\,d (left), box depth as a function of time of day and of time since the start of the TESS orbit (middle), and the depth at the candidate ephemeris in the common-mode light curve of 310 field stars compared with the target (right). \label{fig:vet}}
\end{figure*}

\begin{figure*}
\centering
\includegraphics[width=\textwidth]{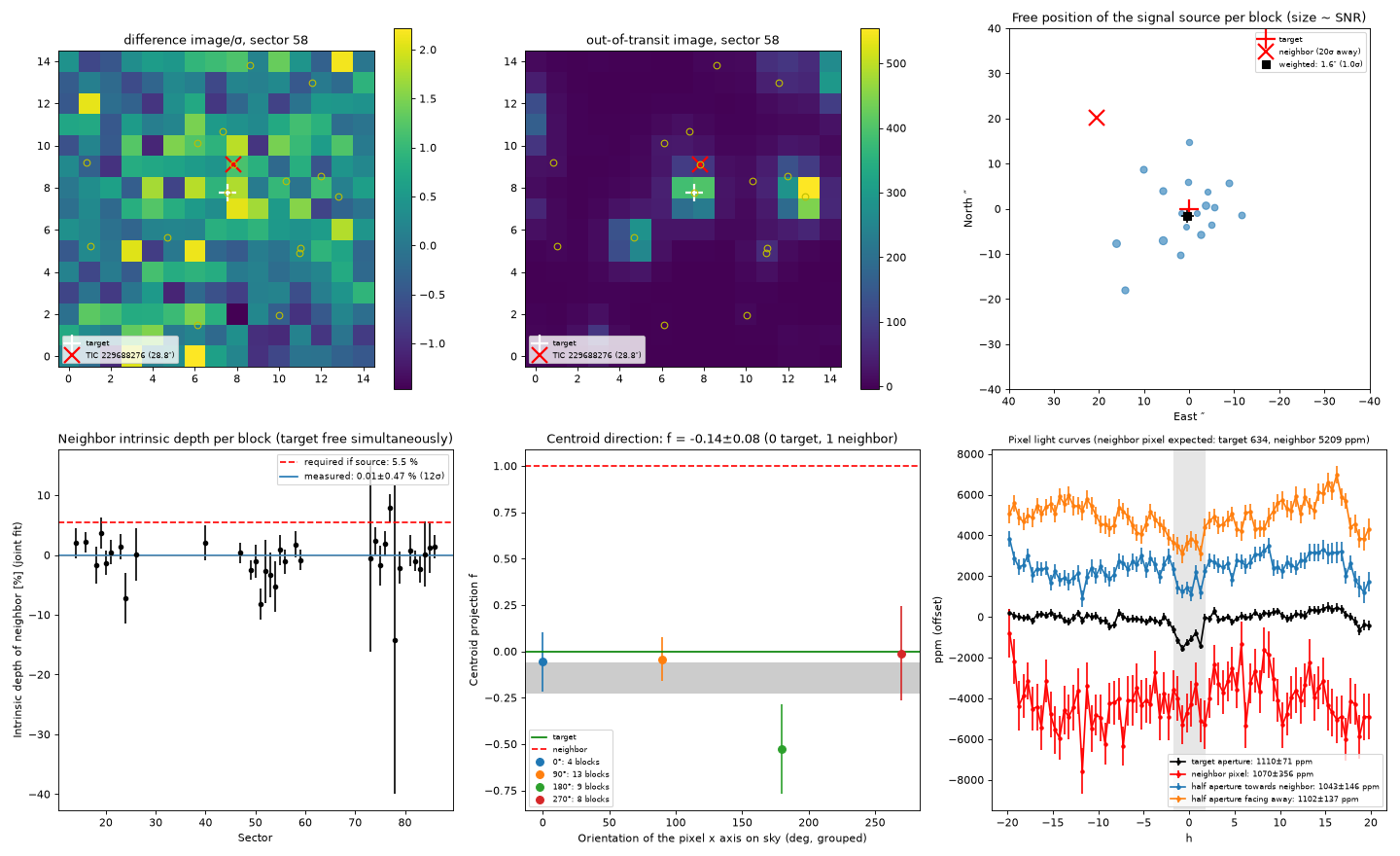}
\caption{Example of the pixel-level analysis for \tic{229688275}, where the M dwarf TIC~229688276 (28.8\arcsec\ NE, $\Delta T=4.4$) would need a 5.5\% eclipse to produce the signal. Top: difference image divided by its uncertainty and out-of-transit image for one sector (sector 58; white cross: target; red cross: neighbor; circles: Gaia DR3 sources), and the free position of the difference-image source for each sector block. Bottom: intrinsic depth of the neighbor per block in a joint fit with the target (measured $0.01\pm0.47\%$, versus 5.5\% required), the projection of the centroid shift onto the target--neighbor direction for different sky orientations of the pixel grid, and light curves of the target aperture, of the neighbor's pixel and of the two half-apertures. \label{fig:pix}}
\end{figure*}

\setlength{\tabcolsep}{3pt}
\begin{deluxetable*}{rrrrllrllrrlll}
\tabletypesize{\scriptsize}
\tablecaption{Planet candidates \label{tab:cand}}
\tablehead{
\colhead{TIC} & \colhead{RA} & \colhead{Dec} & \colhead{$T$} & \colhead{$P$} & \colhead{$T_0$} & \colhead{$k^2$} & \colhead{$T_{14}$} & \colhead{$R_p$} & \colhead{$T_{\rm eq}$} & \colhead{SNR} & \colhead{$N_{\rm tr}/N_{\rm sec}$} & \colhead{FPP} & \colhead{Assess.} \\
\colhead{} & \colhead{(deg)} & \colhead{(deg)} & \colhead{(mag)} & \colhead{(d)} & \colhead{(BTJD)} & \colhead{(ppm)} & \colhead{(h)} & \colhead{(\rearth)} & \colhead{(K)} & \colhead{} & \colhead{} & \colhead{} & \colhead{(\%)}
}
\startdata
7803642 & 275.2527 & +45.8007 & 11.82 & 5.4134647(182) & 2688.9579(19) & 733 & $2.46\pm0.08$ & $2.16\pm0.12$ & 860 & 14.3 & 51/12 & 0.042 & 65 \\
9828308 & 260.9693 & +33.0001 & 11.20 & 2.5843804$(^{+119}_{-79})$ & 2599.2100(19) & 674 & $1.29\pm0.13$ & $1.22\pm0.09$ & 650 & 9.7 & 30/5 & 0.0018$^{\rm a}$ & 65 \\
20821913 & 284.7832 & +34.4148 & 10.58 & 16.331241$(^{+51}_{-71})$ & 2604.8976(17) & 1455 & $3.57\pm0.07$ & $3.20\pm0.17$ & 590 & 25.5 & 13/9 & 0.021 & 57 \\
38699429 & 66.1898 & $-$62.0085 & 15.27 & 11.718155(13) & 3005.2244(10) & 24500 & $1.43\pm0.06$ & $2.84\pm0.12$ & 250 & 29 & 40/31 & 0.11 & \nodata \\
79490453 & 321.6874 & $-$50.2086 & 14.04 & 8.3743569(95) & 2851.7884(12) & 7663 & $1.55\pm0.08$ & $2.27\pm0.12$ & 350 & 12.5 & 20/8 & 0.042 & 70 \\
116046773 & 266.6858 & +36.1047 & 10.36 & 5.650287(16) & 2586.8116(12) & 867 & $2.07\pm0.07$ & $2.28\pm0.12$ & 740 & 19.9 & 25/7 & 0.07 & 65 \\
118244692 & 30.6884 & +25.5372 & 12.20 & 0.42332382(41) & 2674.71698(75) & 780 & $0.64\pm0.04$ & $1.26\pm0.08$ & 1220 & 12 & 232/5 & 0.081 & 62 \\
137499615 & 132.3189 & +78.6222 & 11.63 & 0.9919160(15) & 2632.2226(9) & 517 & $1.19\pm0.05$ & $1.57\pm0.10$ & 1270 & 15 & 176--192/8 & 0.055$^{\rm c}$ & 65 \\
137609439 & 151.1145 & +80.3989 & 12.41 & 4.294046(10) & 2453.8834$(^{+11}_{-13})$ & 2150 & $1.36\pm0.06$ & $2.25\pm0.12$ & 540 & 15 & 40/8 & 0.099 & 70 \\
147685784 & 189.5194 & +61.1952 & 11.39 & 0.9795542(18) & 2299.4687(12) & 363 & $1.47\pm0.05$ & $1.55\pm0.11$ & 1550 & 16.3 & $\approx$187/9 & 0.059 & 65 \\
149390648 & 84.0726 & $-$62.2042 & 13.36 & 2.8368725(63) & 2577.7948$(^{+30}_{-18})$ & 683 & $1.09^{+0.11}_{-0.17}$ & $0.98\pm0.08$ & 580 & 9.6 & $\approx$340/44 & 0.11 & \nodata \\
161046279 & 223.7354 & +48.8282 & 12.17 & 2.7297364(60) & 2535.6380(15) & 1315 & $1.73^{+0.07}_{-0.06}$ & $2.63\pm0.13$ & 870 & 16.6 & 41/6 & 0.007$^{\rm a}$ & 72 \\
199608547 & 248.7101 & +56.7091 & 12.66 & 1.9174762(18) & 2686.73468(73) & 1582 & $1.28\pm0.03$ & $2.43\pm0.12$ & 910 & 26 & $\approx$240/23 & 0.072 & 68 \\
201247574 & 0.2336 & $-$59.1772 & 12.05 & 0.46110943(49) & 3397.14626(86) & 402 & $1.01\pm0.04$ & $1.34\pm0.07$ & 1460 & 14.6 & 343/10 & 0.037 & 65 \\
229688275 & 263.0850 & +59.3178 & 12.40 & 17.313667(50) & 2675.4812(20) & 959 & $3.52\pm0.09$ & $2.38\pm0.14$ & 560 & 16 & 53/35 & 0.019 & 67 \\
240488148 & 323.6285 & +42.6435 & 10.17 & 1.5125158(29) & 2876.0632(12) & 367 & $1.41\pm0.06$ & $1.42\pm0.08$ & 1160 & 17 & 85/6 & 0.085 & 65 \\
262843927 & 52.5739 & $-$63.5016 & 11.98 & 14.516841$(^{+52}_{-44})$ & 2196.6696$(^{+30}_{-24})$ & 972 & $3.03\pm0.10$ & $1.92\pm0.09$ & 440 & 14 & 21/12 & 0.033 & 65 \\
264003924 & 288.6464 & +83.9551 & 12.79 & 0.33503803(40) & 2671.87871(69) & 557 & $0.66\pm0.03$ & $1.12\pm0.07$ & 1340 & 14 & $\approx$1130/18 & 0.066 & 63 \\
264392845 & 296.3659 & +71.4347 & 11.38 & 3.866426(22) & 2677.3028(21) & 269 & $1.86\pm0.12$ & $1.42\pm0.09$ & 1000 & 13 & 241/42 & 0.11 & 60 \\
271016943 & 116.2964 & +10.2007 & 11.67 & 1.4446904(25) & 2566.61195(103) & 865 & $1.28\pm0.06$ & $2.20\pm0.13$ & 1140 & 17 & $\approx$100/8 & 0.049 & 63 \\
284190863 & 275.5792 & +52.9100 & 11.07 & 18.703614(64) & 2739.5855(20) & 1037 & $3.65\pm0.10$ & $2.62\pm0.13$ & 586 & 21 & 22/20 & 0.025 & 65 \\
306470257 & 118.4045 & $-$67.3169 & 12.93 & 5.923537(15) & 2997.9314(21) & 822 & $2.40^{+0.14}_{-0.11}$ & $2.16^{+0.27}_{-0.24}$ & 700 & 11 & 177/45 & 0.038 & 60 \\
308023474 & 260.5029 & +45.8761 & 12.11 & 2.0748644(34) & 2712.5072(11) & 649 & $1.17\pm0.05$ & $1.19\pm0.09$ & 760 & 10 & 94/9 & 0.0008$^{\rm a}$ & 65 \\
309149950 & 123.7612 & $-$60.7001 & 11.61 & 13.350312(25) & 2472.81858(170) & 1387 & $3.83\pm0.08$ & $3.38\pm0.17$ & 695 & 23 & 34/17 & 0.014 & 67 \\
309780779 & 126.2095 & $-$62.9028 & 10.03 & 8.7235724(122) & 2550.45057(120) & 658 & $1.11\pm0.06$ & $1.92^{+0.17}_{-0.14}$ & 720 & 14 & 38/15 & 0.25 & 62 \\
347005276 & 39.3932 & +6.7801 & 13.53 & 3.7972734$(^{+156}_{-124})$ & 2527.6920(16) & 4520 & $1.06^{+0.08}_{-0.14}$ & $2.71^{+0.36}_{-0.21}$ & 550 & 11.5 & 34/6 & 0.127 & 60 \\
350475802 & 176.9812 & +9.0737 & 11.77 & 2.3713819(190) & 2550.7432(39) & 616 & $2.18\pm0.14$ & $2.16\pm0.15$ & 1220 & 12 & 44/5 & 0.037 & 63 \\
382098683 & 79.9727 & $-$59.6827 & 11.98 & 4.3516849(92) & 2625.9410(15) & 401 & $1.79\pm0.07$ & $1.45\pm0.09$ & 820 & 14 & 207/42 & 0.13 & 65 \\
438260608 & 46.0527 & +19.7312 & 14.14 & 8.382825$(^{+59}_{-79})$ & 2731.8866(26) & 6591 & $1.59\pm0.12$ & $2.43\pm0.18$ & 365 & 9.9 & 13/5 & 0.079 & 60 \\
441702749 & 215.1096 & +52.2781 & 12.66 & 3.151127(13) & 2560.55177(210) & 1527 & $1.67\pm0.12$ & $2.80\pm0.20$ & 860 & 12 & 34/6 & 0.020 & 60 \\

\enddata
\tablecomments{RA/Dec: Gaia DR3 (J2016.0). $T_0$: BJD$_{\rm TDB}-2457000$. Uncertainties in parentheses refer to the last digits. $k^2=(R_p/R_\star)^2$ of the reference fit. $N_{\rm tr}/N_{\rm sec}$: transits with data / sectors. FPP: TRICERATOPS, pixel-excluded neighbors at zero depth, no contrast curve unless marked: (a) archival AO contrast curve, (c) seeing-limited contrast curve. For \tic{309149950} the 9.4\arcsec\ neighbor was retained in the FPP calculation (FPP 0.012, NFPP 0 if it is set to zero depth). $P$, $T_0$ and $T_{14}$ are taken from the fit adopted in the vetting summary, which for \tic{79490453} (own TESScut photometry), \tic{137499615} and \tic{149390648} (joint SPOC+QLP fits) and \tic{309780779} (all products) is not the density-prior fit. Assess.: subjective probability of a planet on the target (Section~\ref{sec:vetting}). Further notes in Section~\ref{sec:tabnotes}.}
\end{deluxetable*}
\setlength{\tabcolsep}{6pt}

\begin{deluxetable*}{rlrllllllll}
\tabletypesize{\scriptsize}
\tablecaption{Host stars and additional parameters \label{tab:stars}}
\tablehead{
\colhead{TIC} & \colhead{Gaia DR3} & \colhead{$d$} & \colhead{$T_{\rm eff}$} & \colhead{$R_\star$} & \colhead{$M_\star$} & \colhead{RUWE} & \colhead{SpT} & \colhead{$S$} & \colhead{$b$} & \colhead{NFPP} \\
\colhead{} & \colhead{} & \colhead{(pc)} & \colhead{(K)} & \colhead{(\rsun)} & \colhead{(\msun)} & \colhead{} & \colhead{} & \colhead{(\searth)} & \colhead{} & \colhead{}
}
\startdata
7803642 & 2121277716064933504 & 176 & $4940\pm140$ & $0.73\pm0.03$ & $0.80\pm0.06$ & 0.98 & K2--K3V & 91 & 0.31 & 0 \\
9828308 & 1333878715994201344 & 36.20 & $3432\pm157$ & $0.431\pm0.013$ & $0.426\pm0.009$ & 1.23 & M2.5--M3V & 30 & 0.48 & 0 \\
20821913 & 2092171998314448896 & 99.6 & $4703\pm140$ & $0.77\pm0.035$ & $0.76\pm0.06$ & 0.89 & K4V & 20 & 0.46 & 0 \\
38699429 & 4676612253064169344 & 57.4 & $2914\pm157$ & $0.166\pm0.005$ & $0.137\pm0.020$ & 1.09 & M4.5V & 0.66 & 0.38 & 0 \\
79490453 & 6466719437664599808 & 57.4 & $3231\pm157$ & $0.238\pm0.007$ & $0.208\pm0.005$ & 1.08 & M4V & 2.4 & 0.34 & 0 \\
116046773 & 4608570247290179200 & 62.5 & $4250\pm130$ & $0.709\pm0.028$ & $0.67\pm0.03$ & 0.89 & K6--K7V & 50 & 0.66 & $3\times10^{-5}$ \\
118244692 & 105396233996759808 & 56.0 & $3550\pm120$ & $0.415\pm0.012$ & $0.409\pm0.009$ & 1.14 & M2V & 370 & 0.61 & 0 \\
137499615 & 1137982474480568320 & 89.75 & $4250\pm100$ & $0.632\pm0.027$ & $0.613\pm0.022$ & 1.15 & K7V & 430 & 0.51 & 0 \\
137609439 & 1132559859227065344 & 60.75 & $3339\pm157$ & $0.446\pm0.013$ & $0.442\pm0.010$ & 1.21 & M3V & 14 & 0.69 & 0 \\
147685784 & 1580154344060544896 & 151 & $4993\pm122$ & $0.748\pm0.047$ & $0.83\pm0.10$ & 0.86 & K2V & 960 & 0.21 & 0 \\
149390648 & 4757656533594499840 & 74.0 & $3382\pm157$ & $0.345\pm0.010$ & $0.328\pm0.020$ & 1.23 & M3--M4V & 19 & 0.33 & 0 \\
161046279 & 1590798922288878592 & 123.0 & $4000\pm120$ & $0.666\pm0.019$ & $0.639\pm0.014$ & 1.01 & K7--M0V & 94 & 0.55 & 0 \\
199608547 & 1430402028589360128 & 122.1 & $3965\pm157$ & $0.561\pm0.024$ & $0.555\pm0.021$ & 1.08 & K7--M0V & 113 & 0.62 & 0 \\
201247574 & 4918283671897810560 & 100.4 & $3845\pm157$ & $0.613\pm0.018$ & $0.598\pm0.012$ & 1.16 & M0V & 760 & 0.30 & 0 \\
229688275 & 1434798425832957440 & 191.2 & $4736\pm112$ & $0.705\pm0.035$ & $0.725\pm0.040$ & 1.03 & K3--K4V & 16 & 0.34 & 0 \\
240488148 & 1967568881023980032 & 58.84 & $4400\pm100$ & $0.680\pm0.025$ & $0.69\pm0.04$ & 1.04 & K5V & 300 & 0.51 & 0 \\
262843927 & 4673750877131752832 & 83.6 & $3750\pm100$ & $0.566\pm0.017$ & $0.559\pm0.012$ & 1.31 & M0.5--M1V & 6.2 & 0.24 & 0 \\
264003924 & 2302635463214552832 & 78.3 & $3560\pm110$ & $0.435\pm0.019$ & $0.430\pm0.016$ & 1.11 & M2.5V & 540 & 0.49 & 0 \\
264392845 & 2263694025533860608 & 149.3 & $4940\pm110$ & $0.794\pm0.030$ & $0.81\pm0.05$ & 0.99 & K2--K3V & 167 & 0.67 & 0 \\
271016943 & 3149092355257147392 & 109.6 & $4210\pm130$ & $0.686\pm0.029$ & $0.654\pm0.024$ & 1.25 & K5V & 283 & 0.66 & 0 \\
284190863 & 2148453279817193856 & 134.4 & $5080\pm130$ & $0.745\pm0.030$ & $0.84\pm0.06$ & 0.89 & K1V & 20 & 0.34 & 0 \\
306470257 & 5274176825394436608 & 176.2 & $4132\pm130$ & $0.69\pm0.07$ & $0.65\pm0.08$ & 1.13 & K7V & 41 & 0.48 & 0 \\
308023474 & 1361698082455751936 & 61.4 & $3730\pm105$ & $0.430\pm0.018$ & $0.425\pm0.016$ & 1.21 & M0.5--M1V & 56 & 0.51 & 0 \\
309149950 & 5290173443970242048 & 191.1 & $5090\pm90$ & $0.83\pm0.03$ & $0.84\pm0.05$ & 0.97 & K1--K2V & 39 & 0.24 & 0.001 \\
309780779 & 5276948866008892928 & 74.9 & $5040\pm85$ & $0.686\pm0.03$ & $0.82\pm0.045$ & 0.89 & K2V & 45 & 0.94 & $\le2\times10^{-4}$ \\
347005276 & 18549005974298752 & 85.6 & $3450\pm100$ & $0.369\pm0.011$ & $0.356\pm0.008$ & 1.20 & M3V & 15 & 0.79 & 0 \\
350475802 & 3911885595068731520 & 196.9 & $5095\pm116$ & $0.80\pm0.04$ & $0.82\pm0.06$ & 1.01 & K1--K2V & 365 & 0.17 & 0 \\
382098683 & 4762639241115869568 & 128.0 & $4430\pm100$ & $0.666\pm0.028$ & $0.638\pm0.023$ & 1.28 & K5V & 76 & 0.65 & 0 \\
438260608 & 60024096402711296 & 73.3 & $3253\pm157$ & $0.275\pm0.008$ & $0.248\pm0.006$ & 1.06 & M3.5V & 3.0 & 0.43 & 0 \\
441702749 & 1607932161011223040 & 150.4 & $4179\pm126$ & $0.657\pm0.028$ & $0.633\pm0.023$ & 1.00 & K7V--M0V & 91 & 0.64 & 0 \\

\enddata
\tablecomments{Distances are $1/\varpi$ from Gaia DR3 except for \tic{306470257} (TIC~8.2; $1/\varpi=177.4$\,pc). Spectral types are photometric or from archival spectra. $b$ is the impact parameter of the reference fit with stellar-density prior, except for \tic{7803642} and \tic{79490453} (fit without prior). For \tic{116046773} the NFPP includes the bound M dwarf at 9\arcsec.}
\end{deluxetable*}

\subsection{Notes on the tables} \label{sec:tabnotes}

The observed depth at mid-transit exceeds $k^2$ by about 5--20\% because of limb darkening, except for the high-impact-parameter solution of \tic{309780779} ($b=0.94$), where it is smaller. The $R_p$ uncertainties include the uncertainty of $R_\star$ (propagated through the posterior samples, or added in quadrature for \tic{38699429}); for \tic{149390648} $R_\star$ was held fixed, which underestimates the $R_p$ uncertainty by less than 0.01\,\rearth. $T_{\rm eq}$ assumes zero albedo and full heat redistribution. SNR is $\sqrt{\Delta\chi^2}$ of the transit fit against a flat light curve with red-noise-scaled uncertainties, or the equivalent value given in the vetting summary. For \tic{20821913}, 12 of the 13 covered transits show the signal; its $R_p$ may be up to $\sim$10\% larger if the companion indicated by Gaia DR4 is an early M dwarf; for \tic{137499615}, 176 transits enter the bootstrap test and 192 epochs the one-day test; for \tic{309149950}, $N_{\rm tr}$ counts transit epochs. The contrast curve for \tic{137499615} is seeing-limited (Pan-STARRS1 combined with an approximate Gaia limit). No assessment was assigned to two of the first-round candidates, \tic{38699429} and \tic{149390648}. The coordinates of \tic{306470257} are from the Gaia DR3 neighbor list of the stage-2 analysis.

\subsection{Notes on individual systems} \label{sec:special}

\textit{\tic{262843927}: a possible multi-planet system.} The candidate reported in Table~\ref{tab:cand} (planet b, $P=14.52$\,d, $1.92\,\rearth$) orbits an M0.5--M1 dwarf at 84\,pc. The multi-planet search found two further signals at $P=24.108831\pm0.000100$\,d ($k^2=1050\pm93$\,ppm, $2.00\pm0.11\,\rearth$, SNR 11.9, 11 transits in PDCSAP data) and $P=30.234273^{+0.00015}_{-0.00021}$\,d ($935\pm99$\,ppm, $1.88\pm0.11\,\rearth$, SNR 9.8, 9 transits), with TRICERATOPS FPPs of 0.056 and 0.034 before any multiplicity correction. Both are U-shaped and consistent with a common stellar density. However, the depth of the 24.1\,d signal differs between 2018 and later years ($838\pm157$\,ppm in 2018 versus 1520--1750\,ppm in 2020 and 2023, with a poorly constrained $727\pm336$\,ppm in 2021; $p=0.0025$ from injection calibration), the 30.2\,d signal has only one usable, shallow transit in sectors 28--30, and the period ratio of 1.2541 lies 0.33\% wide of the 5:4 resonance, where transit-timing variations of hours would be expected for typical masses and eccentricities but are not observed. We therefore list these two signals only as possible additional signals, with an assessed probability of 40\% each, and do not include them in the catalog. The host also shows RUWE\,$=1.31$, a 15$\sigma$ astrometric excess noise and a $\sim$0.3\,mag over-luminosity, suggesting a possible bound companion.

\textit{\tic{309149950}: a K dwarf with a white-dwarf companion.} The host (K1/K2\,V, 191\,pc) has a co-moving white dwarf (Gaia DR3 5290173448264880896, $G=19.93$) at 7.2\arcsec\ (1379\,au projected), classified as a white dwarf by \citet{GentileFusillo2021} ($P_{\rm WD}=0.99$) and listed as a white-dwarf--main-sequence wide binary by \citet{ElBadry2021}. The white dwarf cannot produce the 3.8\,h, 1580\,ppm transits (it would require an eclipse of $\approx$290\% of its own flux), and it is disfavored by the pixel test. A background star of $G=16.3$ at 9.4\arcsec\ is excluded at 5.5$\sigma$ with an injection-calibrated pixel test. The candidate ($3.38\,\rearth$, $P=13.35$\,d) would be a sub-Neptune in a planetary system that survived the post-main-sequence evolution of a companion star.

\textit{\tic{308023474}: a high-velocity, metal-poor host.} The host G~203-64 is a mildly metal-poor M0.5--M1 dwarf (Gaia GSP-Phot [M/H]\,$=-0.31$, 0.41\,mag below the main sequence) with a proper motion of 347\,mas\,yr$^{-1}$ and a radial velocity of $-125.8\pm0.9$\,km\,s$^{-1}$, i.e., a space velocity of about 160\,km\,s$^{-1}$ typical of the thick disk or halo. Robo-AO imaging from 2017 \citep{Lamman2020} shows no companion ($\Delta m=2.4$ at 0.15\arcsec, 4.4 at 0.5\arcsec, 5.7 at 1.7\arcsec), and with this contrast curve the FPP drops from 0.058 to 0.0008. Because of the high proper motion, however, the 2017 image does not cover background sources at the star's position during the 2020--2024 \tess\ observations, and the SNR of the $1.19\,\rearth$ candidate is modest (10).

\textit{\tic{9828308} (G~181-42).} This M2.5--M3 dwarf at 36\,pc has a bound M5.5 companion at 6.1\arcsec, which is not resolved in the \tess\ pixels but is excluded as the host of the signal by the transit duration ($\le0.84$\,h expected versus 1.29\,h observed) and the stellar density. Robo-AO imaging from 2016 \citep{Lamman2020} shows no further companion between 0.15\arcsec\ and 1.7\arcsec, and with this contrast curve the FPP is 0.0018 (0.056 without). The Gaia DR3 astrometry (RUWE 1.23, astrometric excess noise at 24.8$\sigma$) and an over-luminosity of 0.49\,mag hint at an unresolved companion closer than 0.15\arcsec, which is why we do not consider the $1.22\,\rearth$ candidate validated.

\textit{\tic{161046279}.} For this metal-rich K7--M0 dwarf, archival Robo-AO imaging \citep{Lamman2020} excludes companions down to $\Delta m\approx3.7$ at 0.5\arcsec\ and 4.7 at 1\arcsec, and six APOGEE DR17 visits limit the radial-velocity semi-amplitude on the transit ephemeris to $K<0.14$\,km\,s$^{-1}$ (3$\sigma$), which excludes an eclipsing binary or brown dwarf on the target. The FPP decreases from 0.029 to 0.007 with the AO contrast curve. A residual offset of the difference-image source of 2.6--5.3\arcsec\ toward the west (2.1--3.9$\sigma$ depending on the method) keeps this candidate below validation: the largest, model-independent estimate (5.3\arcsec) exceeds the offsets of all 12 on-target injections into the same pixel data (median 1.8\arcsec, maximum 4.1\arcsec; $\approx$3--5$\sigma$ relative to their scatter), although no source that could produce the signal exists at that position in Gaia, Pan-STARRS1 or POSS-I. Gaia DR4 lists an astrometric jerk solution for this star (Section~\ref{sec:dr4}), most likely caused by an outer substellar companion; it does not affect the exclusion of an eclipsing binary on the target.

\textit{\tic{199608547}: a previously reported candidate.} This signal was reported as a planet candidate by the Nigraha search \citep[$P=1.917\pm0.007$\,d;][]{Rao2021} and is listed as TIC~199608547.01 by \citet[][$P=1.91749$\,d, FPP 0.068]{Lastovka2026}; our catalog search missed both reports. Our period, depth and radius agree with theirs. ExoFOP-TESS holds an unpublished Palomar/PHARO AO image in Br$\gamma$ of this K7/M0 dwarf, obtained on 2021 June 19 by the TFOP high-resolution imaging subgroup (PI D.~Ciardi), although the star is neither a TOI nor a CTOI. We did not use this unpublished image in our calculations; without a contrast curve the FPP of the $2.43\,\rearth$, $P=1.92$\,d candidate (SNR 26) is 0.072, dominated by scenarios with an unresolved companion.

\textit{\tic{284190863}: why no SPOC detection.} Only four of the 22 transits of this 18.7\,d candidate fall in two-minute data, one per sector (sectors 15, 18, 25 and 26), with an expected single-sector SNR of 3.8--4.9, below the SPOC threshold of 7.1, and a single transit per sector cannot form a TCE. The remaining 18 transits occur in FFI data only. Combined, the 22 transits reach SNR\,$\approx21$. We found no entry for this star in the SPOC TCE lists of the two-minute data (all single- and multi-sector runs) or in the TESS-SPOC FFI data-validation products (Section~\ref{sec:prior}). The signal is, however, listed in the survey-results table of the TessHunter deposit of \citet{Edwards2026b} (rank 28, $P=18.7036$\,d; Section~\ref{sec:prior}), and we found no other prior report in the sources we searched.

\textit{\tic{306470257}.} The automated pixel test placed the source $\approx$8\arcsec\ toward a $G=16.4$ background subgiant 14.2\arcsec\ to the east. A re-analysis of 43 sectors with an empirical PRF favors the target ($\Delta\chi^2=+41$, positive in all four year blocks; signal fraction on the neighbor $0.15\pm0.12$; free position 1.1$\sigma$ from the target and 4.5$\sigma$ from the neighbor); the original offset arose from sectors dominated by scattered light. The year-1 depth ($1231\pm154$\,ppm) is higher than later ($\approx$660--935\,ppm), which remains a residual risk.

\textit{\tic{38699429}: a temperate sub-Neptune candidate around a late M dwarf.} The deepest candidate (2.5\%) orbits an M4.5 dwarf ($T_{\rm eff}=2914$\,K, $0.166\,\rsun$) at 57\,pc with $S\approx0.66\,\searth$. The 40 transits in 31 FFI sectors have consistent depths, and the transit-derived stellar density ($45^{+11}_{-16}$\,g\,cm$^{-3}$) matches the host. In 2024 (sectors 87--96) only TARS light curves are available, which are not corrected for crowding and yield a shallower depth; difference-image photometry on TESScut cut-outs gives a 2024/2020--2023 depth ratio of $1.10\pm0.12$. TRICERATOPS gives FPP\,$=0.11$ (0.28 if the neighbors excluded by the pixel test are retained).

\textit{\tic{149390648}.} The smallest candidate ($0.98\pm0.08\,\rearth$, $P=2.84$\,d) was detected in SPOC two-minute and QLP data of 44 sectors (about 340 transits). Difference images of 32 sectors favor the target over every neighbor ($\Delta\chi^2\ge43$ in the image and $\ge66$ in the centroid). With SNR 9.6 ($\approx8$ with a conservative red-noise factor) it is the weakest signal of the catalog, and its first-year depth is lower than later ($542\pm167$\,ppm, 2.7$\sigma$).

\textit{\tic{137609439}.} The host appears $\sim$0.8\,mag over-luminous for its color; a metal-rich single star (Gaia GSP-Spec [M/H]\,$=+0.28$) or a near-equal-mass companion would both explain this, the latter increasing the planet radius to $\approx2.5\,\rearth$. No Gaia source lies within 28\arcsec, and POSS-I shows no background star at the present position.

\subsection{Prior reports of the signals} \label{sec:prior}

After the initial analysis we searched more completely for earlier reports of the 30 signals: the TOI and CTOI lists, the NASA Exoplanet Archive, SIMBAD and its bibliography, VizieR (cone search), arXiv (API and full-text search) and the source files and online tables of recent catalog papers \citep{Rao2021,Hotnisky2026,Lafarga2026,Lastovka2026}, the Zenodo deposits (search API and the files of matching records) and GitHub repositories of independent searches, the SPOC TCE statistics of all single-sector (1--109) and multi-sector runs of the two-minute data \citep{SPOCTCE}, and the TESS-SPOC FFI data-validation products of the single-sector runs of sectors 36--86 (all available at MAST) and of the multi-sector run of sectors 56--69 \citep{TESSSPOCDV}. NASA ADS was not searched, and the VizieR cone search failed for \tic{347005276}. Table~\ref{tab:prior} lists every report with the same period (within 0.1\%; aliases of 1/3 to 3 times the period were also searched) or the same transit events. At least 28 of the 30 signals were reported before this work: two in refereed catalogs (\tic{199608547} and \tic{441702749}), four as threshold-crossing events of the SPOC pipelines (\tic{149390648} and \tic{306470257} in the two-minute data, \tic{20821913} and \tic{38699429} in the TESS-SPOC FFI search, both later also listed in the ExoMiner++ 2.0 FFI vetting catalog of \citealt{Martinho2025}), five in the online BLS table of the RAVEN search \citep{Lafarga2026}, where they are not among the vetted candidates, and the others in deposits of independent searches published between 2026 October and December (among them \tic{284190863}, in the survey table of \citealt{Edwards2026b}). For the remaining two signals (\tic{309149950} and \tic{347005276}) we found no prior report in the sources listed above and in the recheck described below; because the search was not exhaustive, this does not establish that they had not been reported elsewhere, and the table is a lower limit. The periods agree with ours to better than 0.1\% by selection; other parameters were not compared systematically.

\textit{Recheck of 2026 December 15.} The search described above found no prior report for three signals (\tic{284190863}, \tic{309149950} and \tic{347005276}). On 2026 December 15 we repeated the search for these three stars and extended it as follows. (i) The directory listings of the TESS-SPOC FFI data-validation products were read for sectors 1--86 and for the multi-sector run of sectors 56--69, not only for sectors 36--86; none of the three stars has a data-validation product. (ii) Period ratios $p/q$ with $p,q\le6$ (tolerance 0.5\%) were compared with all SPOC TCE tables and with every line of our local text index (Zenodo deposits up to 2026 December 14, arXiv sources up to 2026 December 9, and the online tables of RAVEN, \citealt{Lastovka2026} and ExoMiner++) that contains the TIC number, instead of the ratios 1/3--3 at 0.1\%. (iii) A complete clone of the eumemic repository was searched, including all compressed tables of its \texttt{results\_public} directory, and (iv) the TessHunter deposit \citep{Edwards2026b} was read including its survey-results and re-vetting tables, which the first search had found but had not counted as a report. (v) We also queried the NASA Exoplanet Archive tables (positional box of 120\arcsec), SIMBAD, VSX, 26 selected VizieR catalogs on two mirrors, and the Gaia DR3 and DR4 non-single-star and variability tables. This recheck found one match: the TessHunter listing of \tic{284190863}. It is not exhaustive: NASA ADS was still not searched; the GitHub code search requires authentication and could not be used; the VizieR cone search over all catalogs could not be completed because both reachable mirrors cut off the response, so that a listing in a catalog that we did not query by name is not excluded; and only one SIMBAD mirror was reachable.

\textit{The TessHunter listing of \tic{284190863}.} The Zenodo deposit of \citet{Edwards2026b} (created 2026 October 21; the record has a single version) contains a snapshot of the TessHunter repository (commit of 2026 October 20). In the survey-results table of that snapshot the star is listed at rank 28 with $P=18.7036$\,d, a depth of 1.215\,ppt, $R_p=2.58\,\rearth$ and the light-curve verdict ``promising planet candidate''; no epoch is given. In the re-vetting document of the same snapshot, dated 2026 September 3, which rejects all 405 survivors of the survey, the signal fails the depth-consistency criterion (22 of 30 events kept, depth 0.948\,ppt), and the star is not in the release candidate list of the deposit. The period agrees with ours (18.703614\,d) within the rounding of the table. We count this listing as a prior report of the signal, although the authors themselves did not retain it as a candidate.

\begin{deluxetable*}{rlll}
\tabletypesize{\scriptsize}
\tablecaption{Prior public reports of the 30 signals \label{tab:prior}}
\tablehead{\colhead{TIC} & \colhead{$P$ (d)} & \colhead{Earliest report found (date)} & \colhead{Further reports}}
\startdata
7803642 & 5.4135 & \parbox[t]{6.6cm}{\raggedright \citealt{Lafarga2026}, online BLS table (2026 Apr 20)} & \parbox[t]{7.7cm}{\raggedright \citealt{Edwards2026a,Patil2026}} \\
9828308 & 2.5844 & \parbox[t]{6.6cm}{\raggedright \citealt{Eumemic2026} (2026 Oct 10)} & \parbox[t]{7.7cm}{\raggedright \citealt{Watt2026,Patil2026}} \\
20821913 & 16.331 & \parbox[t]{6.6cm}{\raggedright TESS-SPOC FFI TCE, sector 40 (2021 Aug)} & \parbox[t]{7.7cm}{\raggedright TESS-SPOC FFI TCEs, sectors 41 and 53; \citealt{Martinho2025}} \\
38699429 & 11.718 & \parbox[t]{6.6cm}{\raggedright TESS-SPOC FFI TCE, sectors 56--69 (by 2025 Mar)} & \parbox[t]{7.7cm}{\raggedright \citealt{Martinho2025,Benoit2026a,Park2026,Reckling2026c,Gathright2026,Goyal2026}} \\
79490453 & 8.3744 & \parbox[t]{6.6cm}{\raggedright \citealt{Barve2026a} (2026 Nov 4)} & \parbox[t]{7.7cm}{\raggedright \citealt{Claybrook2026}} \\
116046773 & 5.6503 & \parbox[t]{6.6cm}{\raggedright \citealt{Lafarga2026}, online BLS table (2026 Apr 20)} & \parbox[t]{7.7cm}{\raggedright \citealt{Molina2026a,Edwards2026b,Reckling2026e,Barve2026c}} \\
118244692 & 0.42332 & \parbox[t]{6.6cm}{\raggedright \citealt{Reckling2026a} (2026 Nov 25)} & \parbox[t]{7.7cm}{\raggedright --} \\
137499615 & 0.99192 & \parbox[t]{6.6cm}{\raggedright \citealt{Eumemic2026} (2026 Oct 10)} & \parbox[t]{7.7cm}{\raggedright \citealt{Patil2026,Claybrook2026}} \\
137609439 & 4.2940 & \parbox[t]{6.6cm}{\raggedright \citealt{Eumemic2026} (2026 Oct 8)} & \parbox[t]{7.7cm}{\raggedright \citealt{Park2026,Patil2026,Claybrook2026}} \\
147685784 & 0.97955 & \parbox[t]{6.6cm}{\raggedright \citealt{Lafarga2026}, online BLS table (2026 Apr 20)} & \parbox[t]{7.7cm}{\raggedright \citealt{Molina2026a,Reckling2026b}} \\
149390648 & 2.8369 & \parbox[t]{6.6cm}{\raggedright SPOC TCE, sectors 1--96 (2026 Jun)} & \parbox[t]{7.7cm}{\raggedright \citealt{Park2026,Mukesh2026,Claybrook2026}} \\
161046279 & 2.7297 & \parbox[t]{6.6cm}{\raggedright \citealt{Eumemic2026} (2026 Oct 10)} & \parbox[t]{7.7cm}{\raggedright \citealt{Reckling2026a,Patil2026,Claybrook2026}} \\
199608547 & 1.9175 & \parbox[t]{6.6cm}{\raggedright \citealt{Rao2021} (2021 Jan)} & \parbox[t]{7.7cm}{\raggedright \citealt{Lastovka2026,Watt2026,Reckling2026a,Claybrook2026}} \\
201247574 & 0.46111 & \parbox[t]{6.6cm}{\raggedright \citealt{Claybrook2026} (2026 Dec 1)} & \parbox[t]{7.7cm}{\raggedright --} \\
229688275 & 17.314 & \parbox[t]{6.6cm}{\raggedright \citealt{Eumemic2026} (2026 Oct 10)} & \parbox[t]{7.7cm}{\raggedright \citealt{Gilmore2026,Patil2026}} \\
240488148 & 1.5125 & \parbox[t]{6.6cm}{\raggedright \citealt{Eumemic2026} (2026 Oct 10)} & \parbox[t]{7.7cm}{\raggedright \citealt{Molina2026b,Patil2026,Claybrook2026,Hoyer2026}} \\
262843927 & 14.517 & \parbox[t]{6.6cm}{\raggedright \citealt{Eumemic2026} (2026 Oct 8)} & \parbox[t]{7.7cm}{\raggedright \citealt{Pinho2026,Claybrook2026}; 24.11-d signal: \citealt{Pinho2026,Edwards2026b,Claybrook2026}; 30.23-d signal: \citealt{Claybrook2026}} \\
264003924 & 0.33504 & \parbox[t]{6.6cm}{\raggedright \citealt{Goyal2026} (2026 Nov 16)} & \parbox[t]{7.7cm}{\raggedright --} \\
264392845 & 3.8664 & \parbox[t]{6.6cm}{\raggedright \citealt{Lafarga2026}, online BLS table (2026 Apr 20)} & \parbox[t]{7.7cm}{\raggedright --} \\
271016943 & 1.4447 & \parbox[t]{6.6cm}{\raggedright \citealt{Eumemic2026} (2026 Oct 10)} & \parbox[t]{7.7cm}{\raggedright \citealt{Patil2026}} \\
284190863 & 18.704 & \parbox[t]{6.6cm}{\raggedright \citealt{Edwards2026b}, survey-results table (2026 Oct 21)$^{\rm c}$} & \parbox[t]{7.7cm}{\raggedright --} \\
306470257 & 5.9235 & \parbox[t]{6.6cm}{\raggedright SPOC TCE, sectors 1--96 (2026 Jun)} & \parbox[t]{7.7cm}{\raggedright \citealt{Drack2026,Claybrook2026}} \\
308023474 & 2.0749 & \parbox[t]{6.6cm}{\raggedright \citealt{Eumemic2026} (2026 Oct 8)} & \parbox[t]{7.7cm}{\raggedright \citealt{Edwards2026b,Reckling2026a,Patil2026}} \\
309149950 & 13.350 & \parbox[t]{6.6cm}{\raggedright none found$^{\rm a}$} & \parbox[t]{7.7cm}{\raggedright --} \\
309780779 & 8.7236 & \parbox[t]{6.6cm}{\raggedright \citealt{Eumemic2026} (2026 Oct 10; listed as a signal with centroid offset)} & \parbox[t]{7.7cm}{\raggedright \citealt{Reckling2026d}} \\
347005276 & 3.7973 & \parbox[t]{6.6cm}{\raggedright none found$^{\rm a,b}$} & \parbox[t]{7.7cm}{\raggedright --} \\
350475802 & 2.3714 & \parbox[t]{6.6cm}{\raggedright \citealt{Eumemic2026} (2026 Oct 10)} & \parbox[t]{7.7cm}{\raggedright \citealt{Patil2026}} \\
382098683 & 4.3517 & \parbox[t]{6.6cm}{\raggedright \citealt{Lafarga2026}, online BLS table (2026 Apr 20)} & \parbox[t]{7.7cm}{\raggedright \citealt{Edwards2026b,Nguyen2026}} \\
438260608 & 8.3828 & \parbox[t]{6.6cm}{\raggedright \citealt{Claybrook2026} (2026 Dec 1)} & \parbox[t]{7.7cm}{\raggedright --} \\
441702749 & 3.1511 & \parbox[t]{6.6cm}{\raggedright \citealt{Eumemic2026} (2026 Oct 10)} & \parbox[t]{7.7cm}{\raggedright \citealt{Lastovka2026,Patil2026,Claybrook2026}} \\
\enddata
\tablecomments{Reports with a period within 0.1\% of ours (or equal to it within the precision given) or with the same transit events, found in the search described in Section~\ref{sec:prior} (status 2026 December 12; the three signals without a report in that search were rechecked on 2026 December 15). Dates are those of the first public version that we found: for Zenodo deposits the creation date of the record (of its first version), not the publication date that the depositor can set (e.g., the RAVEN online material, Zenodo record 19661443, has a publication date of 2026 March 25 but was created on 2026 April 20); for arXiv the submission date; for the GitHub repository of \citealt{Eumemic2026} the registration date given in its candidate list, or the date of the commit that first contains the signal if earlier (2026 October 8 for \tic{137609439}, \tic{262843927} and \tic{308023474}; \tic{309780779} appears in the false-alarm classifier table of 2026 October 10). Reports at an alias of our period (e.g., at $2P$) are not counted; for example, the eumemic signal lists of 2026 October 8 contain \tic{118244692} and \tic{264003924} at twice our period. SPOC TCE: threshold-crossing event of the two-minute-cadence multi-sector search \citep{SPOCTCE}; TESS-SPOC FFI TCE: threshold-crossing event in the data-validation products of the TESS-SPOC FFI search \citep{TESSSPOCDV}, dated by the modification date of the DV file at MAST (an upper limit to its release); none of these TCEs was promoted to a TOI. The sector-41 FFI TCE of \tic{20821913} is classified as a planet candidate, those of sectors 40 and 53 as false positives, by ExoMiner++ 2.0 \citep{Martinho2025}. \citealt{Lafarga2026}: listed in the online table of BLS signals with a RAVEN planet probability $\ge0.9$, but not among the vetted candidates of that paper. Further reports list each depositor once. The list is a lower limit.\\
$^{\rm a}$\,No prior report found in the sources we searched (Section~\ref{sec:prior}); NASA ADS was not searched.\quad
$^{\rm b}$\,The first VizieR cone search failed for this star; in the recheck of 2026 December 15 the cone search over all catalogs was only partly completed.\quad
$^{\rm c}$\,Rank 28 of the survey-results table in the repository snapshot of the deposit ($P=18.7036$\,d, ``promising planet candidate''); in the re-vetting document of the same snapshot the signal fails the depth-consistency criterion, and it is not in the release candidate list.}
\end{deluxetable*}

\subsection{Ultra-short-period candidates} \label{sec:usp}

Five candidates have $P<1$\,d: \tic{264003924} ($P=8.04$\,h, $1.12\,\rearth$), \tic{118244692} (10.16\,h, $1.26\,\rearth$), \tic{201247574} (11.07\,h, $1.34\,\rearth$), \tic{147685784} (23.5\,h, $1.55\,\rearth$) and \tic{137499615} (23.8\,h, $1.57\,\rearth$). For all five, eclipsing binaries at twice the period were tested through odd/even depths, secondary eclipses and ellipsoidal variations (e.g., $<95$\,ppm for \tic{264003924}, $<33$\,ppm for \tic{147685784}). The candidates around \tic{201247574} and \tic{147685784} are the global maxima of their BLS spectra (13.6$\sigma$ and 14.9$\sigma$), and none of 21 and 25 null runs, respectively, reaches the signal. Because the period of \tic{137499615} is only 0.8\% shorter than one day, we tested for one-day systematics explicitly (Figure~\ref{fig:vet}): the BLS maximum lies at 0.99191\,d rather than at 1.0000\,d or at the sidereal day, the transit drifts through all times of day by 11.7\,min per day, the depth does not depend on time of day or position in the TESS orbit, and the common-mode light curve of 310 field stars shows no signal at the candidate ephemeris ($-6\pm19$\,ppm). Three of the five (\tic{264003924}, \tic{118244692} and \tic{201247574}) have $P<0.5$\,d and thus lie below the lower period limit of the SPOC transit search.

Our search also detected the USP sub-Neptune \tic{9066956}\,b ($P=0.7134475$\,d), which was independently detected in a BLS search of TESS-SPOC FFI light curves of K and M dwarfs and statistically validated by \citet{Velardo2026}. Their approach, a BLS search of FFI light curves of faint K and M dwarfs followed by difference imaging, archival-plate checks and TRICERATOPS validation, is methodologically close to ours. Our independent vetting of this signal gave $R_p=2.82\pm0.13\,\rearth$, in agreement with their $2.81\pm0.13\,\rearth$, and a TRICERATOPS FPP of 0.035 without high-resolution contrast constraints, compared with their FPP of 0.0114 that includes Gaia DR4 constraints. We therefore removed it from our catalog; it nonetheless provides an external check that our pipeline recovers real USP planets in FFI data.

\subsection{Opportunities for ground-based follow-up} \label{sec:followup}

Five candidates have depths above 2\,ppt and are accessible to small telescopes: \tic{38699429} (24.8\,ppt, southern sky), \tic{79490453} (7.7--9.0\,ppt, southern), \tic{438260608} (7.5\,ppt), \tic{347005276} (4.3--4.5\,ppt) and \tic{137609439} (2.3\,ppt, circumpolar from mid-northern latitudes). For \tic{347005276}, two-color photometry would test the remaining background-binary scenario; for \tic{438260608}, whose data end in 2023, a transit observation would also refine the ephemeris (1$\sigma$ uncertainty $\approx$21\,min in early 2027). For several shallower candidates, ground-based observations with a small photometric aperture can exclude the nearby neighbors that are only moderately excluded by the pixel analysis, e.g., the 4.8\arcsec\ neighbor of \tic{240488148} and the bound companion at 9\arcsec\ of \tic{116046773}. Predicted transit times for 2027 are given in the vetting summaries; the propagated 1$\sigma$ timing uncertainties in early 2027 range from about 2 to 21\,min.

\section{Discussion} \label{sec:discussion}

\subsection{Reliability and limitations} \label{sec:limits}

All 30 signals behave like planetary transits on the target star in every test that we applied, and none is listed in the catalogs of TOIs, CTOIs, known planets or variable stars that we checked (prior reports as planet candidates are listed in Table~\ref{tab:prior}). They are nevertheless candidates, not validated planets, for the following reasons.

\textit{Gaia DR4.}\label{sec:dr4} After the main analysis, we cross-matched all 30 hosts with the recently released Gaia DR4 \citep{GaiaDR4}. Twenty-five have no non-single-star solution and RUWE\,$<1.2$; for the 16 of them that are bright enough for the DR4 RV-variability statistics, the RVS epoch velocities are constant. Two hosts have astrometric acceleration solutions (\texttt{JerkColour}). For \tic{20821913} the acceleration of $0.039\pm0.005$\,mas\,yr$^{-2}$ implies a companion of at least $\sim$1\,$M_{\rm Jup}$ at 3\,au, 10\,$M_{\rm Jup}$ at 10\,au or 0.09\,$M_\odot$ at 30\,au ($\gtrsim$0.3\arcsec). An M-dwarf companion would dilute the transit and increase $R_p$ by at most $\sim$10\% (3.2--3.5\,\rearth); it cannot host the signal because its density would be inconsistent with the transit duration. For \tic{161046279} only the jerk term is significant; the solution is consistent with a substellar companion on a 3--20\,yr orbit, a stellar companion would require $P\gtrsim30$\,yr, and its dilution would be below 2\%. The DR4 RVS epoch velocities of both stars are constant ($M_2\sin i<6$ and $<15\,M_{\rm Jup}$ at the transit period). For \tic{350475802} and \tic{118244692} the DR4 RV-variability statistics are driven by a single low-S/N epoch each ($+88$ and $+64$\,km\,s$^{-1}$ from the median); without it, the 29 and 52 epochs are constant ($p=0.61$ and $0.77$) and exclude companions above 13 and 4\,$M_{\rm Jup}$ at the transit period. The DR4 \texttt{OrbitalAlternative} solution for \tic{201247574} ($P=1.637$\,d, significance 3.5, periodogram FAP $\approx$11\%) is inconsistent with the constant DR4 RVs ($K<1.5$\,km\,s$^{-1}$ versus $\approx$40\,km\,s$^{-1}$ required) and with the absence of ellipsoidal and beaming signals at that period in the TESS light curve; we consider it spurious. The assessments of \tic{161046279} and \tic{20821913} were lowered by 3 points, and that of \tic{118244692} raised by 2 points because the constant DR4 RVs make a wide companion unlikely as the cause of a discrepant LAMOST velocity. No candidate was removed.

\textit{No new high-resolution imaging or radial velocities.} Only four hosts have archival AO imaging. For all candidates the dominant residual false-positive scenarios involve an unresolved companion within $\sim$1--2\arcsec, in which case the transiting object could still be a planet, but larger. Several hosts show elevated RUWE or astrometric excess noise or are over-luminous, which makes such companions plausible.

\textit{FPP assumptions.} The TRICERATOPS FPPs assume that neighbors excluded by our pixel analysis contribute no signal, rely on the TIC/Gaia stellar parameters and on TRICERATOPS's priors, and in most cases do not include a contrast curve. Our pixel analysis uses a Gaussian or empirical PRF rather than the SPOC data-validation difference-image analysis, and offsets below about 0.1--0.2\,pixel cannot be resolved. Residual offsets of a few arcseconds that we attribute to systematics are noted in the vetting summaries of the affected candidates.

\textit{Subjective elements.} The selection of the 30 signals and the assessment percentages involve subjective judgment, which was exercised by AI-based software agents and not independently verified by the author (Section~\ref{sec:ai}). To make this transparent, the vetting summaries document all tests, including those that remained inconclusive.

\textit{Completeness.} The search is not complete in any well-defined sense. The targets were chosen by heuristic criteria, the search used BLS with a fixed detrending window, the sensitivity to signals below $\sim$300\,ppm is low (Section~\ref{sec:inj}), transits longer than $\sim$10\,h are attenuated by the 1\,d filter, and not all signals above threshold have yet been vetted. The catalog should therefore not be used for occurrence-rate studies.

\textit{Software and reproducibility.} The analysis was carried out with custom Python scripts built on public packages. Some intermediate steps (e.g., the calibration of the consistency rule and two target-list selections) are documented only by their output files. The limb-darkening coefficients were fixed to approximate values for the TESS band, which affects $b$ and $k$ at a level well below the quoted uncertainties for most candidates but contributes to the systematic uncertainty of $R_p$.

\subsection{Comparison with other searches}

Like COUNTESS \citep{Hotnisky2026}, RAVEN \citep{Lafarga2026}, \citet{Lastovka2026} and Planet Hunters TESS \citep{Eisner2021}, this search shows that public \tess\ data still contain small-planet candidates that are not in the TOI catalog. The large overlap with earlier reports (Table~\ref{tab:prior}), most of them from independent searches published in 2026, shows that several groups now find the same signals in the same public data; independent detections and vetting with different methods can nevertheless strengthen the case for individual candidates. For only two of our 30 signals (\tic{309149950} and \tic{347005276}) did we find no prior report in the sources we searched (Section~\ref{sec:prior}). Our candidates are concentrated around K and M dwarfs by construction. Many of them owe their non-detection by the mission pipelines to a combination of low SNR per sector, transits that fall mostly in FFI data, and (for three candidates) periods below 0.5\,d. The independent detection of \tic{9066956}\,b by \citet{Velardo2026} and our recovery of known planets indicate that the pipeline finds real signals; ground-based and high-resolution follow-up are needed to establish the planetary nature of the candidates presented here.

\section{Summary} \label{sec:summary}

\begin{enumerate}
\item We searched public \tess\ light curves of 10,334 two-minute targets and 55,080 FFI targets (K and M dwarfs) and of 9,351 known-planet hosts with a BLS-based pipeline, a two-stage automated triage and individual vetting.
\item We present 30 planet candidates that are not TOIs or CTOIs; at least 28 of them had been reported before in catalogs, data repositories or SPOC TCE lists (Table~\ref{tab:prior}), for which our analysis is an independent detection and vetting; for the other two we found no prior report in the sources we searched. The candidates have $P=0.34$--18.7\,d and $R_p=0.98$--3.38\,\rearth, and include five ultra-short-period candidates, three candidates with $S<3.1\,\searth$, and a possible multi-planet system (\tic{262843927}).
\item TRICERATOPS FPPs range from 0.0008 to 0.25; no candidate is claimed as validated, because unresolved bound companions are not excluded.
\item High-resolution imaging, reconnaissance spectroscopy and ground-based transit photometry are the most useful next steps; five candidates with depths above 2\,ppt are accessible to small telescopes.
\end{enumerate}

\section{Use of AI tools} \label{sec:ai}

The author initiated and directed this project and is accountable for its publication. The search, the vetting (including the assessments), the analysis and the text of this manuscript were produced with AI-based software agents (Anthropic Claude) under the author's direction. The manuscript was checked in two independent AI-based reviews against the underlying data and the cited sources. The author did not independently verify the technical details.

\section*{Data availability}

All \tess\ data used in this paper are publicly available at MAST. Vetting summaries for all 30 candidates, with additional figures and predicted transit times, were posted to the ExoFOP-TESS target pages of the respective stars on 2026 December 10--11. The candidate tables are available in machine-readable form with this paper (\texttt{candidates.csv}).

\vskip 5.8mm plus 1mm minus 1mm
\noindent This paper includes data collected by the \tess\ mission, which are publicly available from the Mikulski Archive for Space Telescopes (MAST). Funding for the \tess\ mission is provided by NASA's Science Mission Directorate. We acknowledge the use of public \tess\ data from pipelines at the \tess\ Science Office and at the \tess\ Science Processing Operations Center, and of the QLP, TESS-SPOC, TARS, TGLC and TASOC high-level science products. This research has made use of the Exoplanet Follow-up Observation Program (ExoFOP; DOI: 10.26134/ExoFOP5) website, which is operated by the California Institute of Technology, under contract with the National Aeronautics and Space Administration under the Exoplanet Exploration Program, and of the NASA Exoplanet Archive. This work has made use of data from the European Space Agency (ESA) mission Gaia (\url{https://www.cosmos.esa.int/gaia}), processed by the Gaia Data Processing and Analysis Consortium (DPAC). Funding for the DPAC has been provided by national institutions, in particular the institutions participating in the Gaia Multilateral Agreement. This research has made use of the SIMBAD database and the VizieR catalogue access tool, operated at CDS, Strasbourg, France, of the AAVSO International Variable Star Index (VSX), of the Digitized Sky Surveys, of Pan-STARRS1, SkyMapper, DECam/Legacy Surveys, ZTF, APOGEE, GALAH, LAMOST and RAVE data products. We thank the Robo-AO team for making their contrast curves public \citep{Lamman2020}. We thank the authors of the earlier searches listed in Table~\ref{tab:prior} for making their results public.

\vskip 6pt

\noindent Funding for the Sloan Digital Sky Survey IV has been provided by the Alfred P. Sloan Foundation, the U.S. Department of Energy Office of Science, and the Participating Institutions. SDSS-IV acknowledges support and resources from the Center for High Performance Computing at the University of Utah. The SDSS website is www.sdss4.org. SDSS-IV is managed by the Astrophysical Research Consortium for the Participating Institutions of the SDSS Collaboration including the Brazilian Participation Group, the Carnegie Institution for Science, Carnegie Mellon University, Center for Astrophysics | Harvard \& Smithsonian, the Chilean Participation Group, the French Participation Group, Instituto de Astrof\'isica de Canarias, The Johns Hopkins University, Kavli Institute for the Physics and Mathematics of the Universe (IPMU) / University of Tokyo, the Korean Participation Group, Lawrence Berkeley National Laboratory, Leibniz Institut f\"ur Astrophysik Potsdam (AIP), Max-Planck-Institut f\"ur Astronomie (MPIA Heidelberg), Max-Planck-Institut f\"ur Astrophysik (MPA Garching), Max-Planck-Institut f\"ur Extraterrestrische Physik (MPE), National Astronomical Observatories of China, New Mexico State University, New York University, University of Notre Dame, Observat\'ario Nacional / MCTI, The Ohio State University, Pennsylvania State University, Shanghai Astronomical Observatory, United Kingdom Participation Group, Universidad Nacional Aut\'onoma de M\'exico, University of Arizona, University of Colorado Boulder, University of Oxford, University of Portsmouth, University of Utah, University of Virginia, University of Washington, University of Wisconsin, Vanderbilt University, and Yale University.

The Pan-STARRS1 Surveys (PS1) and the PS1 public science archive have been made possible through contributions by the Institute for Astronomy, the University of Hawaii, the Pan-STARRS Project Office, the Max-Planck Society and its participating institutes, the Max Planck Institute for Astronomy, Heidelberg and the Max Planck Institute for Extraterrestrial Physics, Garching, The Johns Hopkins University, Durham University, the University of Edinburgh, the Queen's University Belfast, the Harvard-Smithsonian Center for Astrophysics, the Las Cumbres Observatory Global Telescope Network Incorporated, the National Central University of Taiwan, the Space Telescope Science Institute, the National Aeronautics and Space Administration under Grant No. NNX08AR22G issued through the Planetary Science Division of the NASA Science Mission Directorate, the National Science Foundation Grant No. AST-1238877, the University of Maryland, Eotvos Lorand University (ELTE), the Los Alamos National Laboratory, and the Gordon and Betty Moore Foundation.

The Digitized Sky Survey was produced at the Space Telescope Science Institute under U.S. Government grant NAG W-2166. The images of these surveys are based on photographic data obtained using the Oschin Schmidt Telescope on Palomar Mountain and the UK Schmidt Telescope. The plates were processed into the present compressed digital form with the permission of these institutions. The National Geographic Society - Palomar Observatory Sky Atlas (POSS-I) was made by the California Institute of Technology with grants from the National Geographic Society. The Second Palomar Observatory Sky Survey (POSS-II) was made by the California Institute of Technology with funds from the National Science Foundation, NASA, the National Geographic Society, the Sloan Foundation, the Samuel Oschin Foundation, and the Eastman Kodak Corporation. The Oschin Schmidt Telescope is operated by the California Institute of Technology and Palomar Observatory. The UK Schmidt Telescope was operated by the Royal Observatory Edinburgh, with funding from the UK Science and Engineering Research Council (later the UK Particle Physics and Astronomy Research Council), until 1988 June, and thereafter by the Anglo-Australian Observatory. The blue plates of the southern Sky Atlas and its Equatorial Extension (together known as the SERC-J), the near-IR plates (SERC-I), as well as the Equatorial Red (ER), and the Second Epoch [red] Survey (SES) were all taken with the UK Schmidt telescope at the AAO.

Based on observations obtained with the Samuel Oschin 48-inch Telescope at the Palomar Observatory as part of the Zwicky Transient Facility project. ZTF is supported by the National Science Foundation and a collaboration including current partners Caltech, IPAC, the Oskar Klein Center at Stockholm University, the University of Maryland, the University of California at Berkeley, the University of Wisconsin at Milwaukee, University of Warwick, Ruhr University, Cornell University, Northwestern University and Drexel University. Operations are conducted by COO, IPAC, and UW.

The national facility capability for SkyMapper has been funded through ARC LIEF grant LE130100104 from the Australian Research Council, awarded to the University of Sydney, the Australian National University, Swinburne University of Technology, the University of Queensland, the University of Western Australia, the University of Melbourne, Curtin University of Technology, Monash University and the Australian Astronomical Observatory. SkyMapper is owned and operated by The Australian National University's Research School of Astronomy and Astrophysics. The survey data were processed and provided by the SkyMapper Team at ANU. The SkyMapper node of the All-Sky Virtual Observatory (ASVO) is hosted at the National Computational Infrastructure (NCI). Development and support of the SkyMapper node of the ASVO has been funded in part by Astronomy Australia Limited (AAL) and the Australian Government through the Commonwealth's Education Investment Fund (EIF) and National Collaborative Research Infrastructure Strategy (NCRIS), particularly the National eResearch Collaboration Tools and Resources (NeCTAR) and the Australian National Data Service Projects (ANDS).

The Legacy Surveys consist of three individual and complementary projects: the Dark Energy Camera Legacy Survey (DECaLS; Proposal ID \#2014B-0404; PIs: David Schlegel and Arjun Dey), the Beijing-Arizona Sky Survey (BASS; NOAO Prop. ID \#2015A-0801; PIs: Zhou Xu and Xiaohui Fan), and the Mayall z-band Legacy Survey (MzLS; Prop. ID \#2016A-0453; PI: Arjun Dey). DECaLS, BASS and MzLS together include data obtained, respectively, at the Blanco telescope, Cerro Tololo Inter-American Observatory, NSF's NOIRLab; the Bok telescope, Steward Observatory, University of Arizona; and the Mayall telescope, Kitt Peak National Observatory, NOIRLab. Pipeline processing and analyses of the data were supported by NOIRLab and the Lawrence Berkeley National Laboratory (LBNL). The Legacy Surveys project is honored to be permitted to conduct astronomical research on I'oligam Du'ag (Kitt Peak), a mountain with particular significance to the Tohono O'odham Nation. NOIRLab is operated by the Association of Universities for Research in Astronomy (AURA) under a cooperative agreement with the National Science Foundation. LBNL is managed by the Regents of the University of California under contract to the U.S. Department of Energy. This project used data obtained with the Dark Energy Camera (DECam), which was constructed by the Dark Energy Survey (DES) collaboration. Funding for the DES Projects has been provided by the U.S. Department of Energy, the U.S. National Science Foundation, the Ministry of Science and Education of Spain, the Science and Technology Facilities Council of the United Kingdom, the Higher Education Funding Council for England, the National Center for Supercomputing Applications at the University of Illinois at Urbana-Champaign, the Kavli Institute of Cosmological Physics at the University of Chicago, Center for Cosmology and Astro-Particle Physics at the Ohio State University, the Mitchell Institute for Fundamental Physics and Astronomy at Texas A\&M University, Financiadora de Estudos e Projetos, Fundacao Carlos Chagas Filho de Amparo, Financiadora de Estudos e Projetos, Fundacao Carlos Chagas Filho de Amparo a Pesquisa do Estado do Rio de Janeiro, Conselho Nacional de Desenvolvimento Cientifico e Tecnologico and the Ministerio da Ciencia, Tecnologia e Inovacao, the Deutsche Forschungsgemeinschaft and the Collaborating Institutions in the Dark Energy Survey. The Collaborating Institutions are Argonne National Laboratory, the University of California at Santa Cruz, the University of Cambridge, Centro de Investigaciones Energeticas, Medioambientales y Tecnologicas-Madrid, the University of Chicago, University College London, the DES-Brazil Consortium, the University of Edinburgh, the Eidgenossische Technische Hochschule (ETH) Zurich, Fermi National Accelerator Laboratory, the University of Illinois at Urbana-Champaign, the Institut de Ciencies de l'Espai (IEEC/CSIC), the Institut de Fisica d'Altes Energies, Lawrence Berkeley National Laboratory, the Ludwig Maximilians Universitat Munchen and the associated Excellence Cluster Universe, the University of Michigan, NSF's NOIRLab, the University of Nottingham, the Ohio State University, the University of Pennsylvania, the University of Portsmouth, SLAC National Accelerator Laboratory, Stanford University, the University of Sussex, and Texas A\&M University. BASS is a key project of the Telescope Access Program (TAP), which has been funded by the National Astronomical Observatories of China, the Chinese Academy of Sciences (the Strategic Priority Research Program ``The Emergence of Cosmological Structures'' Grant \# XDB09000000), and the Special Fund for Astronomy from the Ministry of Finance. The BASS is also supported by the External Cooperation Program of Chinese Academy of Sciences (Grant \# 114A11KYSB20160057), and Chinese National Natural Science Foundation (Grant \# 12120101003, \# 11433005). The Legacy Survey team makes use of data products from the Near-Earth Object Wide-field Infrared Survey Explorer (NEOWISE), which is a project of the Jet Propulsion Laboratory/California Institute of Technology. NEOWISE is funded by the National Aeronautics and Space Administration. The Legacy Surveys imaging of the DESI footprint is supported by the Director, Office of Science, Office of High Energy Physics of the U.S. Department of Energy under Contract No. DE-AC02-05CH11231, by the National Energy Research Scientific Computing Center, a DOE Office of Science User Facility under the same contract; and by the U.S. National Science Foundation, Division of Astronomical Sciences under Contract No. AST-0950945 to NOAO.

This work made use of the Third Data Release of the GALAH Survey \citep{Buder2021}. The GALAH Survey is based on data acquired through the Australian Astronomical Observatory, under programs: A/2013B/13 (The GALAH pilot survey); A/2014A/25, A/2015A/19, A2017A/18 (The GALAH survey phase 1); A2018A/18 (Open clusters with HERMES); A2019A/1 (Hierarchical star formation in Ori OB1); A2019A/15 (The GALAH survey phase 2); A/2015B/19, A/2016A/22, A/2016B/10, A/2017B/16, A/2018B/15 (The HERMES-TESS program); and A/2015A/3, A/2015B/1, A/2015B/19, A/2016A/22, A/2016B/12, A/2017A/14 (The HERMES K2-follow-up program). We acknowledge the traditional owners of the land on which the AAT stands, the Gamilaraay people, and pay our respects to elders past and present. This paper includes data that has been provided by AAO Data Central (datacentral.aao.gov.au).

Guoshoujing Telescope (the Large Sky Area Multi-Object Fiber Spectroscopic Telescope LAMOST) is a National Major Scientific Project built by the Chinese Academy of Sciences. Funding for the project has been provided by the National Development and Reform Commission. LAMOST is operated and managed by the National Astronomical Observatories, Chinese Academy of Sciences.

Funding for RAVE has been provided by: the Leibniz Institute for Astrophysics Potsdam (AIP); the Australian Astronomical Observatory; the Australian National University; the Australian Research Council; the French National Research Agency; the German Research Foundation (SPP 1177 and SFB 881); the European Research Council (ERC-StG 240271 Galactica); the Istituto Nazionale di Astrofisica at Padova; the Johns Hopkins University; the National Science Foundation of the USA (AST-0908326); the W. M. Keck foundation; the Macquarie University; the Netherlands Research School for Astronomy; the Natural Sciences and Engineering Research Council of Canada; the Slovenian Research Agency; the Swiss National Science Foundation; the Science \& Technology Facilities Council of the UK; Opticon; Strasbourg Observatory; the Universities of Basel, Groningen, Heidelberg and Sydney.

\facilities{TESS, Gaia, MAST, ExoFOP, PS1, KPNO:2.1m (Robo-AO)}

\software{astropy \citep{Astropy2013,Astropy2018,Astropy2022}, astroquery \citep{Ginsburg2019}, batman \citep{Kreidberg2015}, emcee \citep{ForemanMackey2013}, lightkurve \citep{Lightkurve2018}, matplotlib \citep{Hunter2007}, numpy \citep{Harris2020}, scipy \citep{Virtanen2020}, TESScut/astrocut \citep{Brasseur2019}, TRICERATOPS \citep{Giacalone2020,Giacalone2021}, wotan \citep{Hippke2019}, CuPy}

\bibliography{references}{}
\bibliographystyle{aasjournal}

\end{document}